\documentclass[sigconf,screen,nonacm]{acmart}

\usepackage{amsmath}
\usepackage{booktabs,graphicx,multirow,array}
\makeatletter
\let\hyxmp@parse@acmart\relax
\makeatother
\providecommand{\Description}[1]{}

\begin{document}

\title[Cross-Channel Resource Sharing for Diffusion LLM Inference]{Cross-Channel Resource Sharing for \texorpdfstring{\\}{}Diffusion LLM Inference on GPU--PNM Systems}

\newcommand{\roadAuthor}[2]{#1\texorpdfstring{\textsuperscript{#2}}{}}
\newcommand{\roadAuthors}{%
  \roadAuthor{Tenghao Zhao}{1,2}, \roadAuthor{Linye Wei}{1,2},
  \roadAuthor{Weikai Xu}{1}, \roadAuthor{Yunhe Wang}{3}, \roadAuthor{Meng Li}{2,1}}
\author{\roadAuthors}
\newcommand{\roadSchools}{%
  \textsuperscript{1}School of Integrated Circuits\quad
  \textsuperscript{2}Institute for Artificial Intelligence\\
  \textsuperscript{3}School of Electronics Engineering and Computer Science}
\ifcsname acm@copyrightmode\endcsname
  \affiliation[obeypunctuation=true]{%
    \roadSchools\\
    \institution{Peking University}, \city{Beijing}, \country{China}}
\else
  \affiliation{\roadSchools\\Peking University, Beijing, China}
\fi
\renewcommand{\shortauthors}{Zhao et al.}

\begin{abstract}
Diffusion large language models (dLLMs) process varying numbers of tokens across denoising steps and requests, shifting batched GEMM and per-request attention between compute- and memory-intensive regimes. This creates an opportunity to exploit the GPU's substantial compute capacity and the high internal memory bandwidth of processing-near-memory (PNM). However, conventional PNM binds compute to memory banks or channels. Prior systems therefore either separate GPU access and PNM computation by channel or use data replication or additional memory-access paths, making adaptation across steps and user requests difficult or costly.

To address these challenges, we present Resource-Decoupled Operator-Aware Dataflow (ROAD), a channel-granular framework for dLLM inference on a platform with a GPU and hybrid-bonded PNM. ROAD keeps weight and KV-cache partitions in their assigned channels, while two independent networks on the logic die forward work to idle processing elements and route GPU traffic to available die-to-die links. Its operator-aware dataflow partitions batched GEMM and per-request attention, and a lightweight runtime mapper selects channel modes and one- or two-stage plans using workload shape, input locations, and communication costs. Across four dLLM decoding methods and three datasets, ROAD achieves geometric-mean speedups of $1.86\times$, $1.56\times$, and $1.36\times$ and energy-efficiency gains of $1.45\times$, $1.28\times$, and $1.05\times$ over GPU-only, Duplex-like, and H$^2$-LLM-like mappings, respectively.
\end{abstract}

\maketitle

\section{Introduction}
Diffusion large language models (dLLMs) generate tokens through iterative denoising rather than strictly sequential autoregressive decoding~\cite{nie2025LargeLanguageDiffusion,ye2025Dream7BDiffusion,bie2025LLaDA20ScalingDiffusion}. By decoding multiple tokens in parallel, dLLMs can reduce sequential decoding steps. However, repeated denoising incurs redundant computation that can negate the latency gains from parallel decoding~\cite{wu2026FastdLLMTrainingfree}. Recent decoding methods reduce this overhead through block refinement, selective refresh, and cache reuse~\cite{wu2026FastdLLMV2,lu2026AdaBlockdLLMSemanticAware,liu2026DLLMCacheAccelerating}. These methods reduce redundant computation, but the number of tokens processed varies across denoising steps and requests. Consequently, the same operator may be compute-bound in one step or request and memory-bound in another. For example, a refresh step may process a long sequence, whereas subsequent refinement touches only a small block. This variation changes the sizes of batched fully connected (FC) GEMMs and the number of attention queries, potentially shifting the dominant bottleneck between compute throughput and memory bandwidth across steps and requests. This creates an opportunity to pair the GPU's compute capacity with the high internal memory bandwidth of processing-near-memory (PNM) as dLLM workloads evolve.

Prior GPU--PNM work targets autoregressive LLMs, with prompt prefill followed by token-by-token decoding~\cite{parkAttAccUnleashingPower2024,liH2LLMHardwareDataflow2025}. AttAcc maps batched FC layers to the GPU, where weight reuse raises arithmetic intensity, and bandwidth-intensive attention to PNM~\cite{parkAttAccUnleashingPower2024}. This split assumes stable resource preferences, but dLLM refresh and refinement can change them across steps and requests. LibraPIM and Duplex explore dynamic load balancing and concurrent memory access~\cite{cho2025LibraPIMDynamic,yunDuplexDeviceLarge2024a}. Their concurrency mechanisms consume DRAM or interconnect area and require memory-stack redesign. H$^2$-LLM selects hardware and dataflows offline using expected batch and sequence lengths, without online adaptation to dLLM workloads~\cite{liH2LLMHardwareDataflow2025}.

Changing dLLM workloads require online adjustment of the GPU--PNM work split across steps and requests while keeping weight and KV-cache partitions resident. However, GPU reads and PNM computation share a channel's DRAM banks, so their access modes are mutually exclusive to avoid row-buffer interference~\cite{panStratumSystemHardwareCoDesign2025b,liH2LLMHardwareDataflow2025}. \emph{Assigning more channels to PNM reduces GPU-visible DRAM bandwidth, whereas assigning more to GPU would otherwise leave more PNM compute capacity idle.} Conventional PIM devices such as HBM-PIM and GDDR6-AiM place compute units beside DRAM banks to exploit local bandwidth~\cite{leeHardwareArchitectureSoftware2021a,kwonSystemArchitectureSoftware2022}. Their local datapaths tie computation to nearby banks, so a unit cannot process another channel's data without moving it or adding interconnect. Hybrid-bonded PNM (HB-PNM) instead stacks DRAM dies above a separate logic die, where processing elements (PEs) and custom interconnect can be implemented without modifying the DRAM banks~\cite{yueExploitingSimilarityOpportunities2024,liH2LLMHardwareDataflow2025}. This separation opens an opportunity for cross-channel sharing of compute and communication resources as dLLM workloads change.

We present \textbf{ROAD}, a channel-granular runtime framework for dLLM inference on a GPU--HB-PNM platform. ROAD fixes the physical locations of weight and KV-cache partitions while selecting channel modes for each operator. On the logic die, a PE NoC forwards work to PEs in GPU-access channels and returns partial results; an independent egress NoC routes GPU reads to D2D ports with available capacity. ROAD batches compatible FC rows into GEMMs and processes attention separately for each request and head. Mixed one-stage plans divide resident partitions between GPU and PNM. When this coarse split leaves the engines with unequal work, two-stage plans also divide input rows or queries and rotate channel modes between stages. To keep the decision online, ROAD filters channel patterns by mesh topology, screens plans with an analytical resource model, and schedules the shortlist with compute, memory, PE NoC, and egress NoC costs. It selects by predicted latency and avoids marginal mode switches.

We evaluate ROAD across four dLLM decoding methods, three datasets, and batch sizes of 1, 4, and 16. Across 36 cases on the same hardware, ROAD achieves geometric-mean speedups of $1.86\times$, $1.56\times$, and $1.36\times$ and energy-efficiency gains of $1.45\times$, $1.28\times$, and $1.05\times$ over GPU-only, Duplex-like, and H$^2$-LLM-like mappings, respectively. Our contributions to efficient dLLM inference are:

\noindent\hangindent=1.2em\hangafter=1
$\bullet$ We characterize how changing GEMM rows and per-request attention queries shift the GPU--PNM work split at runtime.

\noindent\hangindent=1.2em\hangafter=1
$\bullet$ We design GPU--HB-PNM execution with fixed weight/KV placement and PE and egress NoCs for cross-channel resource sharing.

\noindent\hangindent=1.2em\hangafter=1
$\bullet$ We develop an online mapper that selects one- and two-stage plans using compute, memory, NoC, and mode-switch costs.

\section{Background}
\subsection{dLLM Decoding Paradigms and Dynamics}\label{sec:dllm-background}
\begin{figure}[!t]
    \centering
    \includegraphics[pagebox=cropbox,clip,width=\linewidth]{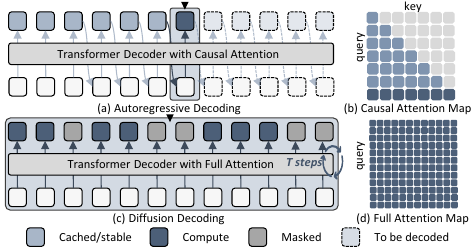}
    \caption{Autoregressive and diffusion decoding paradigms. (a, b)~Autoregressive decoding commits tokens sequentially with causal attention. (c, d)~Diffusion decoding refines multiple tokens in parallel with bidirectional attention.}
    \label{fig:decoding-paradigms}
    \Description{}
\end{figure}

dLLMs break the token-by-token generation process of autoregressive decoding by enabling bidirectional attention and parallel decoding~\cite{nie2025LargeLanguageDiffusion, ye2025Dream7BDiffusion, bie2025LLaDA20ScalingDiffusion}. As shown in Figure~\ref{fig:decoding-paradigms}, autoregressive decoding generates tokens strictly left-to-right and commits one token per step. dLLMs formulate generation as iterative refinement: a sequence initialized with \texttt{[MASK]} tokens is denoised over \(T\) steps, and each step selects which masked positions to unmask for the next iteration~\cite{maEfficientDiffusionModels2024}. Each step executes a full transformer forward pass, including \(Q,K,V,O\) projections, attention, and FFNs.

\begin{figure}[!t]
    \centering
    \includegraphics[pagebox=cropbox,clip,width=\linewidth]{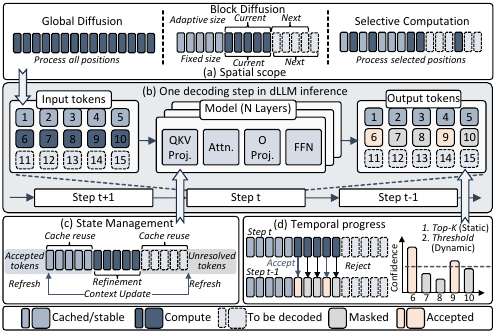}
    \caption{(a)~Spatial scope of processed tokens. (b)~Each decoding step processes active tokens through transformer layers and produces candidate outputs. (c)~State management determines which cached states are reused or refreshed as refinement updates the local context. (d)~Temporal progress decides which output tokens are accepted after each step.}
    \label{fig:dllm-decoding-process}
    \Description{}
\end{figure}

\begin{figure}[!t]
    \centering
    \includegraphics[pagebox=cropbox,clip,width=\linewidth]{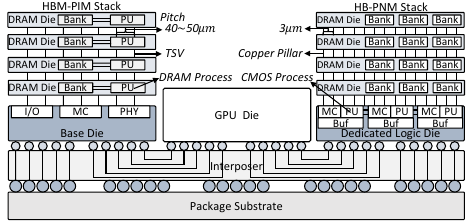}
    \caption{HBM-PIM and HB-PNM in a 2.5D package. HBM-PIM places compute logic (PU) in DRAM dies, while HB-PNM uses a Cu--Cu-bonded dedicated logic die; both stacks co-integrate with a GPU on an interposer.}
    \label{fig:pnm-organization}
    \Description{}
\end{figure}

dLLM decoding exhibits diverse execution patterns that can be characterized by three dimensions: spatial scope, state management, and temporal progress (Figure~\ref{fig:dllm-decoding-process}). {\bf Spatially}, dLLM methods differ in the token positions processed at each step. {\bf Global diffusion} denoises the entire sequence at each step~\cite{nie2025LargeLanguageDiffusion, ye2025Dream7BDiffusion}, enabling global context and parallelism at the cost of repeated full-sequence computation. {\bf Block diffusion} refines one block (typically 4--64 tokens) at a time while progressing autoregressively across blocks~\cite{bie2025LLaDA20ScalingDiffusion, han2023SSDLMSemiautoregressive, arriola2025BlockDiffusion, liuSequentialDiffusionLanguage2025, wu2026FastdLLMTrainingfree, wu2026FastdLLMV2}. Block diffusion combines bidirectional intra-block attention with causal inter-block attention, reusing finalized blocks' KV caches instead of recomputing the full sequence. Recent variants further adapt dynamic block size to better align blocks with semantic structure~\cite{lu2026AdaBlockdLLMSemanticAware, song2026SemBlockSemantic, luo2026DSBDynamic, wang2026WhenCommit, zhu2026DynamicChunking}. {\bf Selective computation} reduces redundant computation across denoising steps by reusing KV cache or hidden state and recomputing representations only at selected positions based on token states~\cite{liu2026DLLMCacheAccelerating,ma2025DKVCacheCache,jiang2026D2CacheAccelerating,song2025SparsedLLMAccelerating}.

{\bf State management} determines how to manage KV cache and hidden state during decoding. Current decoding steps can reuse cached states from previously decoded tokens. Newly accepted tokens may update the context, requiring cached tokens and unresolved tokens to be refreshed at runtime~\cite{wu2026FastdLLMTrainingfree,liu2026DLLMCacheAccelerating,song2025SparsedLLMAccelerating}. {\bf Temporally}, decoding policies determine the number and positions of tokens committed at each step. Early methods accept a fixed number of highest-confidence tokens per step~\cite{nie2025LargeLanguageDiffusion, ye2025Dream7BDiffusion, ma2026DiffusionDiffusionReclaiming}, ignoring confidence variation across steps. This may keep reliable tokens active too long or commit uncertain tokens too early. Recent methods use confidence thresholds, learned unmasking policies, or cross-step credits to guide token acceptance~\cite{wu2026FastdLLMTrainingfree, wang2026CreditDecodingAccelerating, jazbec2026LearningUnmasking}, which make active token counts and request progress vary across steps and requests.

\subsection{Heterogeneous GPU--HB-PNM Accelerators}\label{sec:HB-PNM}
PNM reduces data movement by placing lightweight processing elements near memory arrays and exploiting high internal memory bandwidth~\cite{mutluModernPrimerProcessing2025, khanLandscapeComputenearmemoryComputeinmemory2024a, ke2020RecNMPAccelerating, xie2021SpaceASparse, zhouDIMMLinkEnablingEfficient2023}. Commercial DRAM-based PNM designs, such as UPMEM~\cite{devauxTrueProcessingMemory2019}, GDDR6-AiM~\cite{kwonSystemArchitectureSoftware2022}, and HBM-PIM~\cite{kimSamsungPIMPNM2023, leeHardwareArchitectureSoftware2021a}, integrate compute logic directly into memory devices, but their compute capability is constrained by DRAM process and area budgets~\cite{heNewtonDRAMmakersAcceleratorinMemory2020a}. Advanced packaging technologies, such as hybrid bonding, address this limitation by stacking memory dies on a dedicated logic die, enabling stronger logic capability and richer cross-bank interconnect while preserving near-memory bandwidth~\cite{panStratumSystemHardwareCoDesign2025b, beyne3DSoCIntegration2021, tianNDPBridgeEnablingCrossBank2024a}. Fine-pitch Cu--Cu interconnects provide higher bandwidth than TSV-based stacking, reaching \(100{,}000~\text{bonds/mm}^{2}\) at a \(3~\mu\text{m}\) pitch versus \(40-50~\mu\text{m}\) TSV pitch~\cite{yueExploitingSimilarityOpportunities2024, liH2LLMHardwareDataflow2025, niu184QPS64MbMm23D2022, adhinarayananFoldedBanks3DStacked2025, wang135GBpsGbit2023}. Existing works show that increasing the number of stacked memory dies can expand capacity for larger models and KV caches~\cite{liHardwareSoftwareCodesign3DDRAMbased2026, moDeepStackScalableAccurate2026, liFullStackPerformanceEvaluation2026a}.

Figure~\ref{fig:pnm-organization} illustrates a GPU--HB-PNM system with a GPU and HB-PNM stacks integrated on a 2.5D interposer. The GPU handles compute-intensive operators (e.g., large GEMM) using high-throughput tensor cores, while the HB-PNM executes memory-bound operators (e.g., GEMV) by exploiting high internal bandwidth~\cite{liCompAirSynergizingComplementary2025, tianNDPBridgeEnablingCrossBank2024a, fu2025H2EALHybridBonding, liH2LLMHardwareDataflow2025}. This complementarity motivates adaptive GPU--HB-PNM operator mapping and dataflow selection as compute and bandwidth demands vary across dLLM decoding steps.

\section{Motivation}\label{sec:motivation}
\subsection{Dynamic dLLM Execution Patterns}\label{sec:dynamic-ai}
\begin{figure}[!t]
    \centering
    \includegraphics[pagebox=cropbox,clip,width=\linewidth]{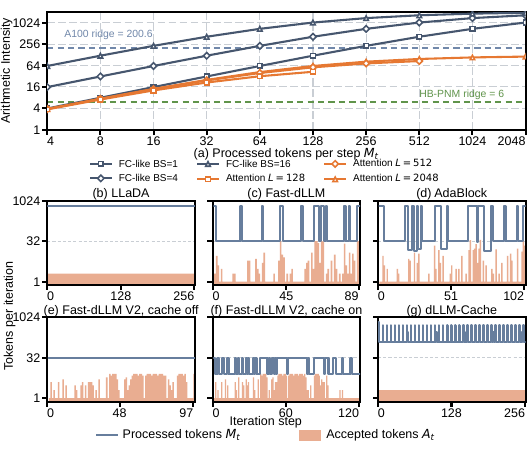}
    \caption{Dynamic dLLM workloads. (a) Operator arithmetic intensity versus processed tokens. (Dashed lines mark the GPU~\cite{nvidia2020A100} and H$^2$-LLM HB-PNM~\cite{liH2LLMHardwareDataflow2025} ridge points) (b)--(g) Per-step processed and accepted tokens across decoding methods.}
    \Description{}
    \label{fig:token-dynamics}
\end{figure}

Figure~\ref{fig:token-dynamics}(b)--(g) compares the per-iteration processed-token count \(M_t\) and accepted-token count \(A_t\) across representative dLLM methods on the same GSM8K request. The request has a 159-token prompt and a 512-token generation length~\cite{cobbe2021TrainingVerifiers}. LLaDA processes the full sequence at every step~\cite{nie2025LargeLanguageDiffusion}. Fast-dLLM begins each 32-token block with a full-sequence refresh and then performs local refinement~\cite{wu2026FastdLLMTrainingfree}. AdaBlock further adjusts the refinement block size during decoding to match semantic boundaries~\cite{lu2026AdaBlockdLLMSemanticAware}. Fast-dLLM V2 refines 32-token blocks without caching; with caching, it combines 8-token sub-block refinement with block-level refreshes~\cite{wu2026FastdLLMV2}. dLLM-Cache periodically refreshes prompt and response states at different intervals and selectively recomputes response tokens with the largest changes between refreshes~\cite{liu2026DLLMCacheAccelerating}. The accepted-token count \(A_t\) varies with the policy: fixed policies maintain a constant \(A_t\), whereas confidence-threshold policies dynamically determine \(A_t\) based on the number of tokens that exceed the threshold.

Cache-based optimizations further vary the workload at each step. Reusing cached states can reduce the number of processed tokens in subsequent steps, whereas refreshing stale states increases it~\cite{ma2025DKVCacheCache,liu2026DLLMCacheAccelerating}. Together with token acceptance and block transitions, these decisions contribute to the varying processed-token counts illustrated in Figure~\ref{fig:token-dynamics}(b)--(g). These variations change operator arithmetic intensity, as shown in Figure~\ref{fig:token-dynamics}(a)~\cite{yuan2024LLMInference}. The arithmetic intensity of FC-like operators increases with batch size \(B\) and the processed-token count \(M_t\), whereas that of attention operators depends primarily on the query-token count and KV-cache length.

\begin{figure}[!t]
    \centering
    \includegraphics[pagebox=cropbox,clip,width=\linewidth]{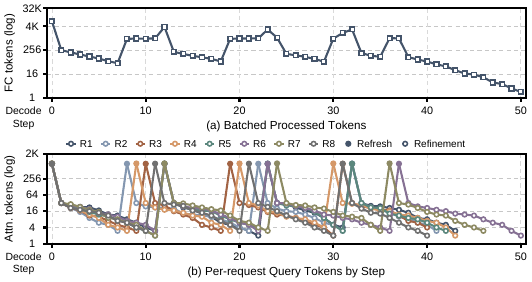}
    \caption{Token trajectories for eight GSM8K requests. (a) Batched FC tokens. (b) Per-request attention queries.}
    \Description{Two line plots over 51 decoding steps. The upper plot shows the total tokens processed by FC-like operators across active requests. The lower plot shows the attention query tokens for eight individual requests; filled points mark refresh and hollow points mark refinement.}
    \label{fig:batched-token-trajectories}
\end{figure}

Figure~\ref{fig:batched-token-trajectories} illustrates how token demand evolves within a batch of eight four-shot GSM8K requests. The eight requests have input lengths ranging from 1,078 to 1,114 tokens with 128 output length. It follows Fast-dLLM's 32-token block decoding~\cite{wu2026FastdLLMTrainingfree}, with one-step delayed reuse of accepted-token states inspired by dKV-Cache~\cite{ma2025DKVCacheCache} and partial refresh inspired by dLLM-Cache~\cite{liu2026DLLMCacheAccelerating}. We further evaluate this configuration on an NVIDIA A100 GPU and observe negligible accuracy degradation. Figure~\ref{fig:batched-token-trajectories}(a) shows the batched FC token count falling during refinement and rising at refresh steps. Panel~(b) shows that requests refresh at different times, producing different attention query counts within the same batch.

Each request's workload changes across decoding steps, while requests can have different query counts at the same step. These intra-request and inter-request variations change the batched FC workload and per-request attention workloads, motivating flexible GPU--PNM execution at request and operator granularity.

\subsection{Limits of Current Heterogeneous Systems}\label{sec:limits-heterogeneous-execution}
To support flexible GPU--PNM execution, both engines must access the weights and KV cache required by their assigned work. One approach equips PNM with dedicated memory, allowing independent GPU and PNM access but requiring data transfers between devices and duplicating data~\cite{parkAttAccUnleashingPower2024}. The other approach uses shared memory, allowing GPU and PNM to access the same weights and KV cache without requiring separate copies~\cite{liORCHESOrchestratedTestTimeComputebased2025,zhao2026RethinkingUnified,seoFACILFlexibleDRAM2025}. Concurrent execution then depends on the memory datapaths: additional row-buffer~\cite{heoNeuPIMsNPUPIMHeterogeneous2024a}, sub-bank~\cite{cho2025LibraPIMDynamic}, or TSV paths~\cite{yunDuplexDeviceLarge2024a} allow overlapping accesses, whereas channel-exclusive designs use different channels for GPU access and PNM computation~\cite{liH2LLMHardwareDataflow2025,panStratumSystemHardwareCoDesign2025b}. These memory organizations constrain feasible mapping and scheduling choices.

\begin{figure}[!t]
    \centering
    \includegraphics[pagebox=cropbox,clip,width=\linewidth]{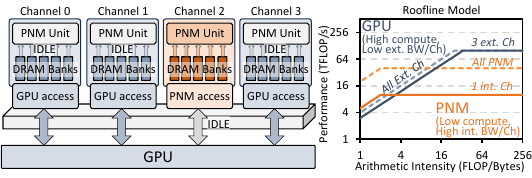}
    \caption{Illustrative four-channel GPU--PNM rooflines (solid: 3 GPU/1 PNM; dashed: all-GPU/all-PNM). Assumed peaks are 100~TFLOP/s for GPU and 10~TFLOP/s per PNM channel; external/internal bandwidths are 1/5~TB/s per channel.}
    \Description{}
    \label{fig:gpu-pnm-execution-patterns}
\end{figure}

\begin{table}[!t]
    \centering
    \caption{GPU--PNM memory access and execution mapping.}
    \label{tab:gpu-pnm-design-space}
    \scriptsize
    \renewcommand{\arraystretch}{1.08}
    \resizebox{\linewidth}{!}{%
    \begin{tabular}{|>{\raggedright\arraybackslash}p{0.14\linewidth}|>{\raggedright\arraybackslash}p{0.28\linewidth}|>{\raggedright\arraybackslash}p{0.31\linewidth}|>{\raggedright\arraybackslash}p{0.18\linewidth}|}
        \hline
        \textbf{System} & \textbf{Memory access} & \textbf{Mapping decision} & \textbf{Operator fission} \\
        \hline
        \hline
        AttAcc~\cite{parkAttAccUnleashingPower2024} & Separate memories & Fixed & FFN-Only \\
        \hline
        NeuPIMs~\cite{heoNeuPIMsNPUPIMHeterogeneous2024a} & Shared; dual row buffers & Fixed & No \\
        \hline
        LibraPIM~\cite{cho2025LibraPIMDynamic} & Shared; dual sub-bank paths & Runtime (batch offload) & No \\
        \hline
        Duplex~\cite{yunDuplexDeviceLarge2024a} & Shared; additional TSV & Runtime (expert assignment) & No \\
        \hline
        H$^2$-LLM~\cite{liH2LLMHardwareDataflow2025} & Shared; exclusive modes & Offline DSE & Yes (offline) \\
        \hline
        ROAD & Shared; exclusive modes & Runtime (request--operator assignment) & Yes (runtime) \\
        \hline
    \end{tabular}
    }
\end{table}

Table~\ref{tab:gpu-pnm-design-space} compares memory access, mapping decisions, and operator fission across representative systems. Concurrent GPU access and PNM computation within a channel can broaden mapping and scheduling choices, but may add area overhead~\cite{heoNeuPIMsNPUPIMHeterogeneous2024a,cho2025LibraPIMDynamic,yunDuplexDeviceLarge2024a}. ROAD adopts channel-exclusive shared memory, as in H$^2$-LLM, to avoid additional concurrent-access paths in the DRAM banks. Each channel operates in GPU-access or PNM-compute mode. However, GPU-access mode leaves the channel's PNM units idle, while PNM-compute mode reduces the memory bandwidth available to the GPU, as shown in Figure~\ref{fig:gpu-pnm-execution-patterns}. For autoregressive decoding, batch size and context length largely determine the workload, allowing H$^2$-LLM to select a dataflow through offline DSE. In dLLMs, query-token counts differ across requests and change within each request over decoding steps, making a fixed offline choice less suitable.

\subsection{Decoupling Opportunities in HB-PNM}
\label{sec:decoupling-opportunities}
\begin{figure}[!t]
    \centering
    \includegraphics[pagebox=cropbox,clip,width=\linewidth]{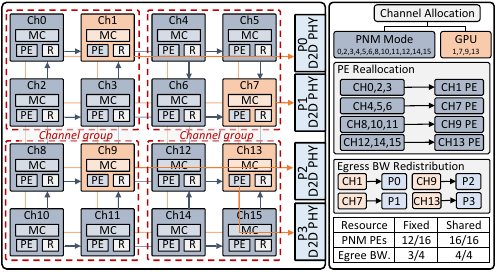}
    \caption{Illustrative cross-channel resource sharing. Inspired by Helios's dual-mesh organization~\cite{liHardwareSoftwareCodesign3DDRAMbased2026}, the stack uses a blue PE NoC for cross-channel PE reallocation and an orange egress NoC to route traffic to shared D2D ports.}
    \Description{A 16-channel HB-PNM stack with four GPU-serving channels and four groups for cross-channel PE sharing. Gray links show PE communication within PE-sharing groups, and orange links show egress routing. The egress NoC routes traffic from Ch13 through the router at PNM-serving Ch15 to the fourth D2D port. The resource table compares 12 versus 16 PEs available for PNM work and three versus four egress ports serving GPU traffic.}
    \label{fig:cross-channel-resource-sharing}
\end{figure}

Conventional PNM architectures place processing units near DRAM banks or channels to exploit high aggregate internal bandwidth~\cite{devauxTrueProcessingMemory2019,kwonSystemArchitectureSoftware2022,kimSamsungPIMPNM2023,leeHardwareArchitectureSoftware2021a}. This locality couples PNM compute and GPU memory bandwidth to each channel's mode: GPU access leaves the local PNM units idle, while PNM computation reduces the bandwidth available to the GPU~\cite{liH2LLMHardwareDataflow2025,panStratumSystemHardwareCoDesign2025b}. Hybrid bonding offers an opportunity to relax this coupling by separating DRAM dies from PNM logic. The logic die can use a more advanced CMOS process for interconnect, enabling a cross-channel communication fabric without modifying the DRAM banks. Figure~\ref{fig:cross-channel-resource-sharing} shows two mesh NoCs: one for PE reallocation and the other for egress bandwidth redistribution.

However, realizing this opportunity requires efficient hardware support and dynamic workload partitioning. First, cross-channel routing must make idle PNM units and GPU-facing paths available to other channels while preserving exclusive access to each DRAM channel. The interconnect and buffers must support this traffic without excessive area and power overhead. Second, the useful GPU--PNM split changes across dLLM steps. A lightweight runtime policy must adapt request assignment, operator partitioning, and resource allocation at each step to balance GPU--PNM execution.

\section{The Proposed ROAD Framework}\label{sec:design}
This section presents ROAD, a channel-granular execution framework for dLLM inference on a GPU--HB-PNM system. As discussed in Section~\ref{sec:motivation}, the GEMM row count and attention query and KV lengths vary across decoding steps and requests, changing the useful division of work between the GPU and PNM. ROAD therefore selects channel modes and GPU--PNM work partitions for each ready operator. Each HB-PNM logic die has two independent networks: a PE NoC carries work to idle PEs, while an egress NoC routes GPU memory traffic to available D2D ports. A unified GEMM--attention dataflow exposes candidate work partitions, and a runtime mapper compares their estimated latency, including computation, communication, and mode switching. We first describe the architecture, then the operator dataflow and runtime mapping policy.

\begin{figure*}[!t]
    \centering
    \includegraphics[pagebox=cropbox,clip,width=\textwidth]{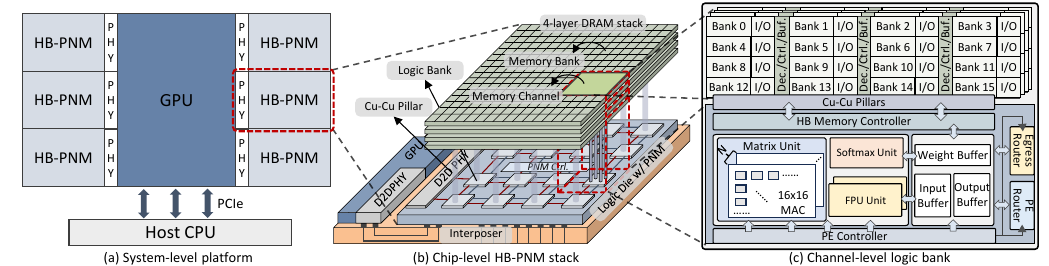}
    \caption{ROAD architecture across system, chip, and channel levels.
    (a)~GPU--HB-PNM platform in 2.5D packaging.
    (b)~HB-PNM stack with four DRAM dies on a logic die and 16 logic banks.
    (c)~Channel-level memory and logic bank architecture.}
    \label{fig:hope_overview}
    \Description{}
\end{figure*}

\subsection{System Overview}\label{sec:system-overview}
\subsubsection{Hardware Architecture}\label{sec:hardware-arch}
ROAD targets a heterogeneous GPU--HB-PNM platform integrated in a 2.5D package (Figure~\ref{fig:hope_overview}). The GPU is connected to six HB-PNM stacks through die-to-die (D2D) links. Figure~\ref{fig:hope_overview}(b) shows one HB-PNM stack with four DRAM dies stacked on a logic die with 16 channels. A logic bank and its processing element (PE) are associated with each channel. Figure~\ref{fig:hope_overview}(c) further illustrates the organization of one logic bank and its associated memory channel. Each PE integrates multiple \(16\times16\) MAC arrays for matrix operations, FP32 FPUs for scalar and vector arithmetic, and an online-softmax unit. The logic die provides two independent mesh networks. The PE NoC carries operands and partial results between logic banks, whereas the egress NoC carries GPU memory traffic from channels to D2D PHYs. For each fixed operator layout, ROAD divides the channels of a stack into logical groups $\mathcal G_{s,j}$ of size $g$, where $s$ indexes the stack and $j$ indexes a group within it. The group size can differ between GEMM and attention layouts. Grouping bounds cross-channel PE sharing and lets the controller reuse one relative mode pattern across equivalent groups, reducing its search space. Weight shards and KV-cache partitions stay in their assigned channels as ROAD selects an execution plan.

\subsubsection{Channel Modes and Resource Sharing}\label{sec:channel-mode-resource-sharing}
Following prior designs~\cite{liH2LLMHardwareDataflow2025,panStratumSystemHardwareCoDesign2025b}, each channel operates in either \emph{GPU-access} or \emph{PNM-compute} mode during execution. In GPU-access mode, the channel serves the GPU, while its otherwise idle PE can process work forwarded from another channel. In PNM-compute mode, its DRAM supplies local PNM work. The two modes are mutually exclusive to avoid row-buffer interference in the DRAM banks. In H$^2$-LLM, each HB-NMP channel comprises a memory die bonded to a logic die, and channel-local execution does not use an inter-PE NoC~\cite{liH2LLMHardwareDataflow2025}. ROAD connects channels within each stack through a PE NoC and uses a separate egress NoC to route GPU traffic to available PHYs.

Let $n_G$ and $n_P=16-n_G$ be the numbers of GPU-access and PNM-compute channels in a stack, $b$ the bandwidth per channel, and $c_{\mathrm{PE}}$ the operator's peak throughput per PE. With $\sigma=1$ for PE sharing and $0$ otherwise, the resource bounds are
\[B_G\leq\min(n_Gb,B_{\mathrm{eg}},B_{\mathrm{D2D}}),\quad B_P\leq n_Pb,\quad C_P\leq(n_P+\sigma n_G)c_{\mathrm{PE}}.\]
Here $B_G,B_P,C_P$ bound GPU-read bandwidth, PNM bandwidth, and PNM compute; $B_{\mathrm{eg}},B_{\mathrm{D2D}}$ bound egress and D2D bandwidth.

PNM-compute channels forward operand tiles to idle PEs over the PE NoC and merge returned partials. PE sharing adds compute, limited by DRAM and PE NoC bandwidth. The egress NoC routes GPU reads across rows to D2D PHYs with spare capacity (Figure~\ref{fig:cross-channel-resource-sharing}).

\subsubsection{System Control}\label{sec:system-control}
ROAD executes one ready operator at a time, batching compatible FC rows into a GEMM and processing attention sequentially by request. For each operator, the runtime selects an execution plan based on its current shape, data locations, and resource capacities. Following prior PNM execution models~\cite{leeHardwareArchitectureSoftware2021a,liSpecPIMAcceleratingSpeculative2024a,liH2LLMHardwareDataflow2025}, execution proceeds in three steps. (1) The GPU gathers distributed inputs from HB-PNM channels through the egress NoC and D2D links when needed, then sends inputs required by PNM to the stacks for distribution over their PE NoCs. (2) The GPU fetches its assigned weight or KV partitions through GPU-access channels, while PNM-compute channels read theirs locally and may forward part of the work to idle PEs in the same channel group over the PE NoC. GPU and PNM computations proceed concurrently when both participate. (3) Each HB-PNM stack combines local partial results, using the PE NoC where cross-channel communication is needed. The GPU then gathers the stack-level results and makes the completed output available to the next dependent operator.

\subsection{Operator-Aware Dataflow}\label{sec:operator-aware-dataflow}
ROAD's operator-aware dataflow abstraction consists of three components: operator partition, channel-mode binding, and execution mapping. First, we identify the weight or KV-cache partitions fixed by the data layout and combine them with relevant input rows or attention queries to define each operator's work units without relocating the resident partitions. Second, we bind the channels holding these partitions to GPU-access or PNM-compute mode for each execution stage, during which channel modes remain fixed. Finally, we map the work units to GPU and PNM and explain one- and two-stage execution for batched GEMM and per-request attention.

\subsubsection{Operator Partition}\label{sec:operator-partition}
For each ready operator, the existing weight or KV-cache placement across the stacks and their channels determines its data partitions. ROAD pairs each input-row or query tile with the partition it needs to form a work unit. Tracking the locations of inputs and partitions reveals the required input transfers and partial-result merges; weights and KV cache remain in place.

\begin{figure}[!t]
    \centering
    \includegraphics[pagebox=cropbox,clip,width=\linewidth]{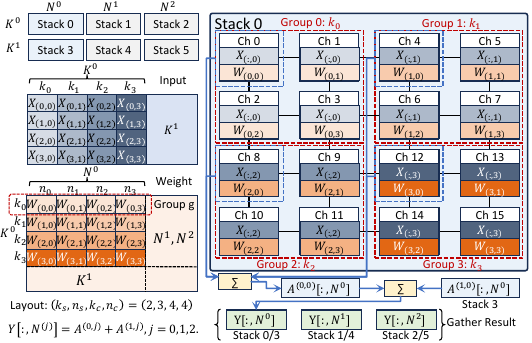}
    \caption{Two-level GEMM partitioning with \((k_s,n_s;k_c,n_c)=(2,3;4,4)\). Each four-channel group holds the \(N\)-shards of one \(K\)-slice; paired stacks reduce partial outputs.}
    \label{fig:road-operator-partition}
    \Description{Six stacks form a two-by-three GEMM layout across K and N. Stack 0 expands into 16 channels grouped by K slice, with four N shards per group. Partial outputs from stack pairs are reduced to form three N partitions of the result.}
\end{figure}

{\bf Batched GEMM.} ROAD batches rows from compatible requests into \(Y[M,N]=X[M,K]W[K,N]\), where \(M=\sum_u m_u\) and request \(u\) contributes \(m_u\) rows. The fixed weight layout \((k_s,n_s;k_c,n_c)\) partitions \(K,N\) first across stacks and then across channels within each stack. Accordingly, \(k_s n_s=6\) and \(k_c n_c=16\). The \(n_c\) channels holding distinct \(N\)-shards of one local \(K\)-slice form a group \(\mathcal G_{s,j}\); hence \(g=n_c\) for this layout. Figure~\ref{fig:road-operator-partition} shows \((k_s,n_s;k_c,n_c)=(2,3;4,4)\). For each stack-level \(K\) partition, three stacks hold different \(N\)-shards and need the corresponding input slice. Within Stack 0, each of the four groups holds one local \(K\)-slice across four \(N\)-shards, one per channel. Using the matching input slice, each shard contributes a partial output. The four partials for the same \(N\)-shard are reduced across groups to form the single stack-level partial result \(A^{(0,0)}\). Stack 3 holds the same \(N\) partition for the other stack-level \(K\)-slice. The stack partials \(A^{(0,0)}\) and \(A^{(1,0)}\) are then reduced to obtain \(Y[:,N^{(0)}]\). The other two \(N\) partitions follow the same pattern.

\begin{figure}[!t]
    \centering
    \includegraphics[pagebox=cropbox,clip,width=\linewidth]{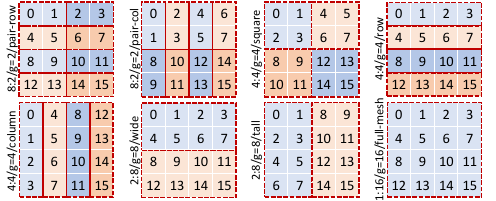}
    \caption{Eight within-stack channel-group layouts on a \(4\times4\) mesh. Dashed boxes mark groups; numbers follow group order. Ratios denote \((k_c,n_c)\) for GEMM or \((h_c,l_c)\) for attention.}
    \label{fig:road-channel-layouts}
    \Description{Eight four-by-four channel meshes show pair-row, pair-col, square, row, column, wide, tall, and full-mesh groups. Dashed outlines mark groups, and cell numbers run from zero to fifteen in group-major order.}
\end{figure}

Partitioning \(N\) increases the number of weight shards that require each input tile, while partitioning \(K\) increases the number of partial results to reduce. In a regular two-level layout, an input tile for one local \(K\) partition has \(D_X=n_s n_c\) logical destinations, and each output tile requires a reduction over \(P_Y=k_s k_c\) partial results. At the stack level, \((k_s,n_s)=(6,1)\) requires the input tile in one stack and reduces six stack-level partial results per output tile; \((1,6)\) requires the input in six stacks and no cross-stack reduction. For the \((2,3)\) layout in Figure~\ref{fig:road-operator-partition}, the counts are three input destinations and two stack-level partial results per output tile. Figure~\ref{fig:road-channel-layouts} shows the \((k_c,n_c)\) tradeoff within a stack. Pair-row and pair-col share \((8,2)\); square, row, and column share \((4,4)\); wide and tall share \((2,8)\); and full-mesh uses \((1,16)\). Layouts with the same split factors have equal logical fanout and reduction counts, but their group shapes change PE NoC paths for forwarding work to idle PEs and returning partial results. ROAD accounts for actual input locations and communication paths when comparing layouts.

\begin{figure}[!t]
    \centering
    \includegraphics[pagebox=cropbox,clip,width=\linewidth]{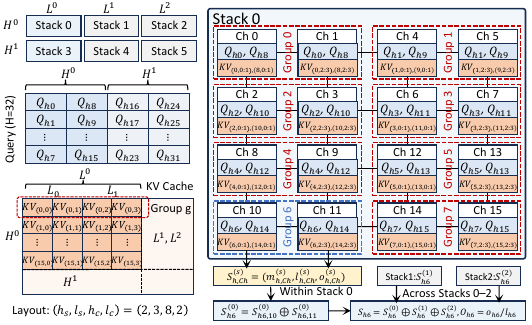}
    \caption{Illustrative two-level attention partitioning with \((h_s,l_s;h_c,l_c)=(2,3;8,2)\). Two-channel groups split KV sequences; same-head states merge within and across stacks.}
    \label{fig:road-attention-partition}
    \Description{Six stacks partition attention heads and KV sequences. Stack 0 expands into eight pairs of channels. The highlighted pair holds sequence partitions for two independent heads, whose local softmax states are merged separately before merging with states from other stacks.}
\end{figure}

{\bf Per-request attention.} ROAD processes \(q_u\) query rows of request \(u\) against its KV cache of length \(L_u\). Attention is partitioned at whole-head granularity: each head retains its full feature width \(d\), while its KV cache is partitioned along the sequence dimension. For head \(h\), \(Q_{u,h}\in\mathbb R^{q_u\times d}\), and a query tile \(Q_{u,h}[R,:]\) has shape \(|R|\times d\). A two-level layout \((h_s,l_s;h_c,l_c)\) assigns complete heads and their sequence partitions across stacks and channels, with \(h_s l_s=6\), \(h_c l_c=16\), and \(g=l_c\). Here \(h_s\) counts stack-level head partitions, \(l_s\) the stacks per head partition, \(h_c\) the channel groups per stack, and \(l_c\) the channels per group. A group may store KV pages for multiple complete heads, which share its channel modes but execute independently. With 32 heads and \((2,3;8,2)\), each head partition has 16 heads and each two-channel group holds two heads. The group shapes in Figure~\ref{fig:road-channel-layouts} apply to \((h_c,l_c)\). Each work unit pairs a query tile with one channel's KV pages of the same head and produces a channel-local online-softmax state \(S=(m,\ell,\mathbf{o})\), where \(m\) is the score maximum, \(\ell\) the normalizer, and \(\mathbf{o}\) the weighted value sum. Sequence partitions require query fanout and stable state merging; different heads produce independent outputs. Figure~\ref{fig:road-attention-partition} illustrates the layout and same-head state merging within and across stacks.

\subsubsection{Channel-Mode Binding}\label{sec:channel-mode-binding}
\begin{figure}[!t]
    \centering
    \includegraphics[pagebox=cropbox,clip,width=\linewidth]{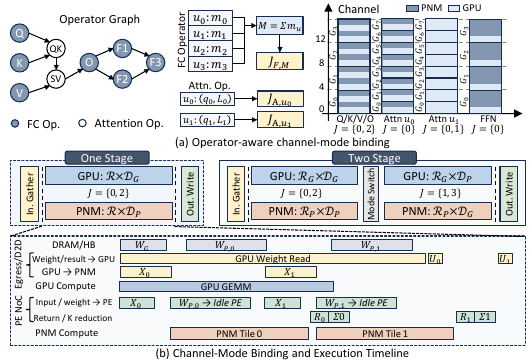}
    \caption{ROAD channel-mode binding and execution. (a) Operator binding. (b) One- and two-stage plans. The Q-projection timeline expands the one-stage plan. PNM Tiles 0 and 1 process successive rows under the same channel modes.}
    \label{fig:road-execution-mapping}
    \Description{Panel (a) shows a decoder operator graph, FC batching and per-request attention, and GPU-access channel selections. Panel (b) compares one- and two-stage work assignments and shows the resource timeline of a one-stage Q projection.}
\end{figure}

For each ready operator, its fixed layout orders the \(g\) channels of each group by local slot \(\ell\in\{0,\ldots,g-1\}\). A GEMM slot holds one local \(N\)-shard, while an attention slot holds one KV-sequence partition for its assigned heads. For stage \(t\), the controller selects GPU-access slots \(J^{(t)}\subseteq\{0,\ldots,g-1\}\) and applies this set to equivalent groups; the remaining slots use PNM-compute mode. For example, with \(g=4\), \(J^{(t)}=\{0,2\}\) assigns the first and third local channels of every group to GPU access. Because each slot maps to a fixed channel and resident data partition, \(J^{(t)}\) identifies the channels that serve GPU reads and whose PEs can accept forwarded PNM work. These channel locations affect egress paths to the D2D PHYs and PE NoC paths for operands and partial results. The slot set may change only between execution stages. Figure~\ref{fig:road-execution-mapping}(a) illustrates operator-specific channel-mode binding.

\subsubsection{Execution Mapping}\label{sec:execution-mapping}
Let \(\mathcal R\) denote GEMM row tiles or attention query tiles, and \(\mathcal D\) their resident weight or KV-cache partitions. For attention, these sets are defined separately for each request and head, so a query is paired only with KV partitions of its own head. Channel-mode binding determines which side may read each partition; execution mapping assigns each valid row--partition pair to GPU or PNM exactly once. In one-stage execution, the data partitions form disjoint sets \(\mathcal D=\mathcal D_G\dot\cup\mathcal D_P\). The GPU computes \(\mathcal R\times\mathcal D_G\) while PNM computes \(\mathcal R\times\mathcal D_P\), concurrently when both sets are nonempty. Either set may be empty, yielding pure PNM or GPU execution; otherwise, both sides contribute to the final output.

In one-stage execution, \(J\) selects which resident weight or KV-cache partitions the GPU accesses; PNM handles the rest, and each participating engine processes all input rows or queries for its partitions. Splitting only these data partitions can leave GPU and PNM execution times far apart because the engines have different throughput and partition choices are coarse. ROAD therefore also considers a finer split of input rows or queries into nonempty sets \(\mathcal R=\mathcal R_G\dot\cup\mathcal R_P\) for two-stage execution. The GPU processes \(\mathcal R_G\) and PNM processes \(\mathcal R_P\) in both stages. In stage 1, GPU-access channels serve \(\mathcal D_G\) for \(\mathcal R_G\), while PNM-compute channels serve \(\mathcal D_P\) for \(\mathcal R_P\); both sides execute concurrently. After stage 1 completes, the modes rotate to the complementary slot set, incurring a switch cost and potentially additional input distribution and partition rereads. Stage 2 processes \(\mathcal R_G\times\mathcal D_P\) on the GPU and \(\mathcal R_P\times\mathcal D_G\) on PNM. The four blocks cover all work:
\[
\underbrace{\bigl(\mathcal R_G\times\mathcal D_G\bigr)\dot\cup\bigl(\mathcal R_P\times\mathcal D_P\bigr)}_{\text{stage 1}}
\dot\cup
\underbrace{\bigl(\mathcal R_G\times\mathcal D_P\bigr)\dot\cup\bigl(\mathcal R_P\times\mathcal D_G\bigr)}_{\text{stage 2}}
=\mathcal R\times\mathcal D.
\]
Figure~\ref{fig:road-execution-mapping}(b) traces PNM Tile 0 and Tile 1 as successive Q-projection row tiles over the same weight shards. PE buffers bound tile size; unretained weights are reread from local HB memory between tiles.

To form the operator output, GEMM reduces partial sums across \(K\) partitions for each output tile. Attention merges partition-local online-softmax states for the same query row and head before normalization. Within a stack, results from forwarded PNM work return over the PE NoC for local aggregation. The GPU gathers stack-level contributions, writes the output to DRAM according to its layout, and may retain a copy in GPU L2 for the next operator.

\subsection{Shape-Aware Runtime Mapping}\label{sec:runtime-mapping}\label{sec:dynamic-execution-mapping}
\begin{figure}[!t]
    \centering
    \includegraphics[pagebox=cropbox,clip,width=\linewidth]{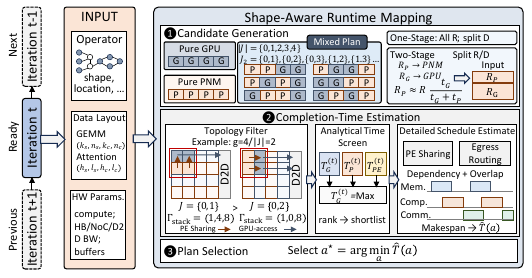}
    \caption{ROAD's shape-aware runtime mapping workflow.}
    \label{fig:road-runtime-mapping}
    \Description{The workflow takes operator shape, data layout, and hardware parameters as input. It generates pure and mixed plans, filters channel patterns by topology, screens plans with analytical resource times, estimates shortlisted plans with dependency-aware PE and egress network scheduling, and selects an execution plan.}
\end{figure}

At each ready operator, ROAD uses its shape and input locations, fixed weight or KV-cache layout, and hardware parameters (Figure~\ref{fig:road-runtime-mapping}). ROAD first generates pure and mixed plans, then prunes mixed channel patterns using the physical mesh topology. An analytical model then shortlists mixed plans using GPU, PNM, and PE NoC costs; pure plans bypass this screen. Finally, ROAD schedules the shortlist and pure endpoints under compute, memory, and both NoC constraints, then selects a plan by predicted latency, favoring current modes for near ties to avoid unnecessary mode switches.

\subsubsection{Candidate Generation}
ROAD defines a plan space for each batched GEMM of shape \(M,K,N\) or per-request attention operator with query count \(q_u\) and KV-cache length \(L_u\). It considers every GPU-access slot count \(|J^{(1)}|=0,\ldots,g\). Counts 0 and \(g\) yield pure PNM and pure GPU plans; each intermediate count admits mixed slot sets. A mixed plan also specifies PE sharing enabled or disabled and one- or two-stage execution. In two-stage plans, \(J^{(2)}=\{0,\ldots,g-1\}\setminus J^{(1)}\), so every channel reverses its mode.

Two-stage candidates also specify a row or query split. Let \(R=M\) for GEMM and \(R=q_u\) for attention, with \(R_P\) assigned to PNM and \(R-R_P\) to the GPU. For each stage mask, ROAD estimates per-row GPU and PNM times \(t_G\) and \(t_P\) from compute throughput and PNM-local HB bandwidth. Balancing \((R-R_P)t_G\) against \(R_Pt_P\) gives \(R_P\approx R t_G/(t_G+t_P)\), which ROAD uses as a split seed. It also considers the busiest stack's D2D time and nearby PNM tile boundaries, where weight or KV-cache rereads can change. Empty splits and plans exceeding PE buffer capacity are discarded.

\subsubsection{Completion-Time Estimation}
ROAD ranks each mixed \(J=J^{(1)}\) lexicographically by \(\Gamma(J)=(d_{\max},\Delta_{\rm row},d_{\rm sum})\): worst PNM-to-idle-PE PE NoC hops, maximum minus minimum GPU-access slots per mesh row, and total PE NoC hops. ROAD scores one representative group and repeats its chosen \(J\) across equivalent groups. Figure~\ref{fig:road-runtime-mapping} shows the resulting stack-wide scores: \(J=\{0,2\}\) wins over \(\{0,1\}\) because both have the same worst hop count, but the former balances rows better. For each count, ROAD retains the best \(J\) and any legal current-mode set to avoid a mode switch.

ROAD screens each mixed plan \(a\) using stage bounds \(T_G^{(t)}\), \(T_P^{(t)}\), and \(T_{\mathrm{PE}}^{(t)}\) for GPU service (compute, DRAM, D2D), PNM service (compute, HB), and PE NoC traffic. Assuming overlap within a stage, it takes their maximum, sums over \(S(a)\in\{1,2\}\) stages, and adds mode-switch cost:
\[
T_{\mathrm{screen}}(a)=T_{\mathrm{mode}}(a)+\sum_{t=1}^{S(a)}\max\bigl\{T_G^{(t)},T_P^{(t)},T_{\mathrm{PE}}^{(t)}\bigr\}.
\]

ROAD's detailed scheduler places input and resident-data transfers, GPU and PNM computation, and reductions on a dependency-aware timeline, allowing overlap through tiling and double buffering where resources permit. On the PE NoC, operands and partial results follow vertical-first XY routes across the \(4\times4\) mesh; ROAD charges the busiest directed link plus path hop delay. On the egress NoC, \(J^{(t)}\) identifies GPU-read source channels. ROAD compares fixed routing to each source row's PHY with flexible mesh routing to any of the four PHYs, using the shortest feasible transfer time under link and shared D2D limits. Let \(T_{\mathrm{stage}}^{(t)}(a)\) be the resulting makespan after the transfers and computations of stage \(t\) are placed on their shared resources. The estimated plan latency is
\[
\widehat T(a)=T_{\mathrm{mode}}(a)+\sum_{t=1}^{S(a)}T_{\mathrm{stage}}^{(t)}(a)+T_{\mathrm{final}}(a),
\]
Here \(T_{\mathrm{mode}}\) includes mode changes, and \(T_{\mathrm{final}}\) covers final GEMM reduction and output writing or same-head attention state merging. The decoder replay charges the attention output write after all request plans complete. Figure~\ref{fig:road-execution-mapping}(b) illustrates how this schedule overlaps transfers and computation while respecting data dependencies, link limits, and channel-mode boundaries.

\subsubsection{Plan Selection}
ROAD first identifies the evaluated plan with the shortest predicted latency:
\[
a^\star=\arg\min_{a\in\mathcal A_{\mathrm{eval}}}\widehat T(a),
\]
where \(\mathcal A_{\mathrm{eval}}\) contains both pure and shortlisted mixed plans. If an evaluated one-stage plan keeps the current physical modes, ROAD retains the fastest such plan unless switching offers sufficient predicted gain. ROAD dispatches the selected plan and tracks physical channel modes through data transfers so the next ready operator's candidates account for the current physical channel state.

\section{Experiments}\label{sec:experiments}
\subsection{Evaluation Methodology}
\subsubsection{Benchmarks:} We evaluate ROAD on four dLLM decoding methods: Fast-dLLM~\cite{wu2026FastdLLMTrainingfree}, Fast-dLLM V2~\cite{wu2026FastdLLMV2}, AdaBlock-dLLM~\cite{lu2026AdaBlockdLLMSemanticAware}, and dLLM-Cache~\cite{liu2026DLLMCacheAccelerating}. We use the GSM8K~\cite{cobbe2021TrainingVerifiers}, HumanEval~\cite{chen2021EvaluatingLarge}, and MBPP~\cite{austinProgramSynthesis} datasets. Each request uses a four-shot prompt and a 256-token output window, and we evaluate \(B=1,4,16\). Fast-dLLM and AdaBlock-dLLM use selective-refresh~\cite{liu2026DLLMCacheAccelerating} and delayed-reuse~\cite{ma2025DKVCacheCache} traces; the other methods use baseline traces. We test accuracy with Fast-dLLM (Table~\ref{tab:srr-accuracy}) and input-length sensitivity across one-, four-, and 16-shot prompts and short-heavy, mean-matched, and long-heavy request mixes to capture request heterogeneity (Figure~\ref{fig:input-length-sensitivity}).

\subsubsection{Baselines:} We compare ROAD with three baselines on the same six-stack platform, data layouts, and decoding traces. \textbf{GPU-only} exposes every channel to the GPU and runs all operators there. \textbf{Duplex-like}~\cite{yunDuplexDeviceLarge2024a} maps each complete GEMM or per-request attention operator to the GPU or PNM by comparing its arithmetic intensity with the PNM compute-to-HB-bandwidth ratio. Our shared platform omits Duplex's additional TSV path, so GPU and PNM cannot access the same memory channel concurrently. \textbf{H$^2$-LLM-like}~\cite{liH2LLMHardwareDataflow2025} adopts simulation-guided offline design-space exploration: it enumerates whole-stack GPU/PNM masks for each operator shape, scores them on separate calibration requests, and fixes the lowest-latency mask as its dataflow mapping for evaluation. These two baselines capture the respective mapping rules on ROAD hardware; neither uses PE sharing or flexible egress routing. All reported latencies include transfer and mode-switch costs.

\subsubsection{Simulation:} Following the evaluation methodologies of AttAcc~\cite{parkAttAccUnleashingPower2024} and HeLioS~\cite{liHardwareSoftwareCodesign3DDRAMbased2026}, we build an event-driven simulator for ROAD that replays dLLM operator traces. For the PNM model, we use Ramulator2~\cite{luo2023Ramulator20} and BookSim2~\cite{jiang2013DetailedFlexible} to model DRAM timing and the two on-chip NoCs, respectively. The simulator schedules GPU and PNM computation, HB accesses, PE and egress NoC transfers, D2D traffic, and channel-mode changes under data dependencies and shared-resource constraints. At each ready operator, it invokes ROAD's runtime mapper (Section~\ref{sec:runtime-mapping}) to select channel modes and GPU--PNM work partitions. Its HB-PNM model tracks per-channel memory traffic, PE execution, and contention on both on-chip NoCs for each selected mapping. ROAD and all baselines use the same traces, hardware assumptions, and timing rules. For energy, we apply component-specific energy coefficients to the selected plans' operation counts and transferred bytes, following H$^2$-LLM~\cite{liH2LLMHardwareDataflow2025}.

\begin{table}[!t]
    \centering
    \caption{Evaluation hardware configuration.}
    \label{tab:hardware-config}
    \footnotesize
    \setlength{\tabcolsep}{2.1pt}
    \renewcommand{\arraystretch}{1.08}
    \begin{tabular}{|>{\raggedright\arraybackslash}p{0.12\linewidth}|
                    >{\raggedright\arraybackslash}p{0.24\linewidth}|
                    >{\raggedright\arraybackslash}p{0.58\linewidth}|}
        \hline
        \textbf{} & \textbf{Parameter} & \textbf{Value} \\
        \hline\hline
        GPU & Compute/cache
            & A100-class; 312 TFLOP/s peak FP16; 40 MiB L2 \\
        \hline
        \multirow{5}{*}{HB-PNM}
            & Stack organization
            & 6 stacks; 4 DRAM dies and 1 logic die per stack;
              16 channels and PEs per stack \\
        \cline{2-3}
            & PE compute
            & \(4\times16\times16\) FP16 MACs (2.048 TFLOP/s at 1 GHz);\newline
              16 two-lane FP32 FPUs (64 GFLOP/s at 1 GHz);\newline
              16-lane online-softmax unit at 1 GHz \\
        \cline{2-3}
            & DRAM / HB I/O
            & 64 banks/channel; 128 GB/s/channel \\
        \cline{2-3}
            & DRAM timing
            & \(t_{\rm CK}=0.625\) ns; \(t_{\rm RCD}=19.4\) ns; \(t_{\rm RP}=16.3\) ns; \(t_{\rm RAS}=28.1\) ns; \(t_{\rm RFC}=260\) ns \\
        \cline{2-3}
            & PE buffers
            & 256/128/256 KiB input/weight/output per channel \\
        \hline
        \multirow{4}{*}{Network}
            & On-chip topology
            & Separate \(4\times4\) PE and egress meshes \\
        \cline{2-3}
            & NoC link and timing
            & 1 GHz, 64 B/flit (64 GB/s/link), 3 ns/hop \\
        \cline{2-3}
            & NoC area model
            & 2 VCs/input port, 4 flits/VC; egress injection 256 GB/s/channel \\
        \cline{2-3}
            & D2D bandwidth
            & 4 $\times$ 64 GB/s PHYs (256 GB/s/stack/direction) \\
        \hline
        Control & Mode switch & 50 ns \\
        \hline
    \end{tabular}
\end{table}

\subsection{System Evaluation}\label{sec:system-eval}

\begin{figure*}[!t]
    \centering
    \includegraphics[pagebox=cropbox,clip,width=\textwidth]{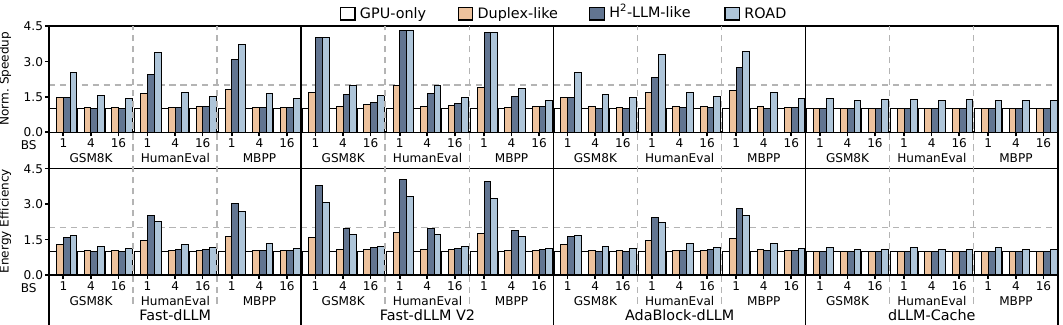}
    \caption{End-to-end performance and energy efficiency across dLLM workloads and dataset profiles.}
    \label{fig:overall-results}
    \Description{A bar chart comparing end-to-end throughput and energy efficiency across dLLM decoding methods, dataset profiles, and batch sizes.}
\end{figure*}

\subsubsection{Performance and Mapping Behavior:} Figure~\ref{fig:overall-results} compares ROAD with GPU-only, Duplex-like, and H$^2$-LLM-like across 36 configurations spanning four dLLM decoding methods, three datasets, and \(B=1,4,16\). Throughput and energy efficiency (generated tokens per joule) are normalized to GPU-only. ROAD achieves geometric-mean speedups of \(1.86\times\), \(1.56\times\), and \(1.36\times\) over GPU-only, Duplex-like, and H$^2$-LLM-like, respectively. The corresponding energy-efficiency gains are \(1.45\times\), \(1.28\times\), and \(1.05\times\). ROAD accelerates every configuration over GPU-only, from \(1.33\times\) for dLLM-Cache at \(B=4\) to \(4.31\times\) for Fast-dLLM V2 at \(B=1\).

\noindent$\blacktriangleright$~{\bf Takeaway 1:} ROAD improves throughput and energy efficiency.

\begin{figure}[!t]
    \centering
    \includegraphics[pagebox=cropbox,clip,width=\linewidth]{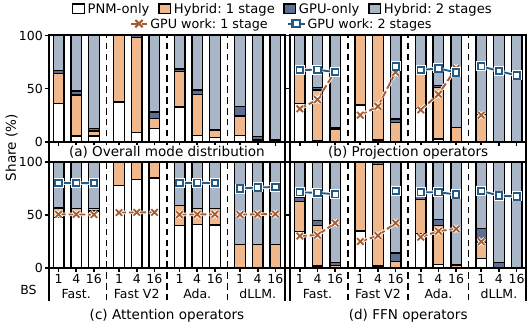}
    \caption{ROAD mode-time shares and Hybrid GPU work fractions. Bars show operator-time shares by mode; lines show GPU matrix-FLOP fractions by stage.}
    \label{fig:dem-analysis}
    \Description{Four panels show ROAD operator-time shares by PNM-only, one-stage Hybrid, GPU-only, and two-stage Hybrid modes. The projection, attention, and FFN panels overlay the original GPU matrix-work fraction for one-stage and two-stage Hybrid plans on a right axis.}
\end{figure}

\begin{figure}[!t]
    \centering
\includegraphics[pagebox=cropbox,clip,width=\linewidth]{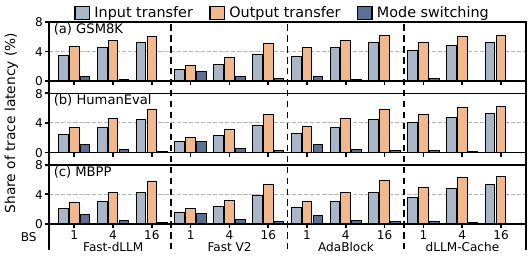}
    \caption{ROAD data-transfer and channel-mode switching overhead across datasets, decoding methods, and batch sizes. Bars show shares of end-to-end trace latency.}
    \label{fig:road-transfer-switch}
    \Description{Three dataset panels show separate bars for input-transfer, output-transfer, and channel-mode switching shares of trace latency by decoding method and batch size.}
\end{figure}

Figure~\ref{fig:dem-analysis} pairs mode-time shares with GPU work fractions. Bars show selected modes; lines show GPU matrix-work fractions for projection, attention, and FFN. At \(B=1\), Fast-dLLM V2 spends about \(37\%\) of operator time in PNM-only and \(63\%\) in one-stage Hybrid; its one-stage projection and FFN plans leave about three quarters of matrix work on PNM. H$^2$-LLM-like keeps every V2 matrix operator on PNM, so both schemes exploit local reads when few GEMM rows can amortize GPU weight transfers. ROAD reaches \(4.19\times\) speedup over GPU-only but is only \(0.5\text{--}0.7\%\) faster than H$^2$-LLM-like across datasets. ROAD moves just \(18\text{--}19\%\) of total matrix FLOPs to the GPU; the small latency gap is consistent with GPU weight reads and D2D traffic offsetting much of that parallelism benefit. For Fast-dLLM V2, H$^2$-LLM-like is thus more energy-efficient at \(B=1,4\). As batches grow, GPU weight reuse improves; two-stage Hybrid dominates projection and FFN with a larger GPU share. ROAD's geometric-mean speedup over GPU-only falls from \(2.74\times\) at \(B=1\) to \(1.44\times\) at \(B=16\), though it rarely selects GPU-only. For dLLM-Cache, ROAD's two-stage row split yields \(1.36\times\), while both mapping baselines run entirely on the GPU in every case.

\noindent$\blacktriangleright$~{\bf Takeaway 2:} ROAD favors PNM-local reads at small batches and uses two-stage splits as GPU weight reuse grows.

\subsubsection{Transfer and Mode-Switch Overheads:}\label{sec:transfer-overheads}
Figure~\ref{fig:road-transfer-switch} separates explicit input transfers, output transfers, and channel-mode switches in ROAD's selected plans. Across 36 traces, these account for mean shares of \(3.6\%\), \(4.7\%\), and \(0.5\%\) of trace latency, respectively. The switch share falls from \(0.9\%\) at \(B=1\) to \(0.2\%\) at \(B=16\) as larger operators amortize each mode change. The explicit transfer and switching costs therefore do not erase ROAD's end-to-end gains.

\noindent$\blacktriangleright$~{\bf Takeaway 3:} Explicit transfers and mode switches consume \(8.8\%\) of trace time on average without erasing ROAD's gains.

\subsection{Sensitivity Analysis}\label{sec:sensitivity}
\subsubsection{Input Length and Request Mix:} 
\begin{figure}[!t]
    \centering
    \includegraphics[pagebox=cropbox,clip,width=\linewidth]{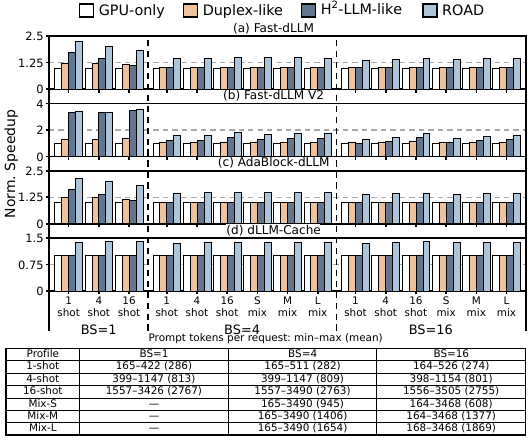}
    \caption{Input-length and request-mix sensitivity.}
    \label{fig:input-length-sensitivity}
    \Description{Input-length and request-mix sensitivity.}
\end{figure}

Figure~\ref{fig:input-length-sensitivity} compares uniform 1-, 4-, and 16-shot prompts with three request-length mixes. Across datasets and decoding methods, ROAD's arithmetic-mean speedup over GPU-only decreases from \(2.27\times\) to \(2.14\times\) at \(B=1\), but increases from \(1.46\times\) to \(1.55\times\) at \(B=4\) and from \(1.36\times\) to \(1.51\times\) at \(B=16\). Longer prompts expand the KV cache, changing the relative amount of attention work; ROAD responds by remapping each ready operator and processing attention separately for each request. Duplex-like assigns a complete operator to one engine, while H$^2$-LLM-like retains calibrated stack masks. H$^2$-LLM-like also gains at \(B=1\), but ROAD remains faster at all three shown uniform lengths. At \(B=4,16\), both baselines' mean speedups stay at or below \(1.12\times\), whereas ROAD's mean remains \(1.39\text{--}1.51\times\) across the three mixes.

\noindent$\blacktriangleright$~{\bf Takeaway 4:} ROAD sustains speedup across prompt lengths and request mixes, with longer inputs yielding larger gains at \(B=4,16\).

\subsubsection{Operator Layout:} 
\begin{figure}[!t]
    \centering
    \includegraphics[pagebox=cropbox,clip,width=\linewidth]{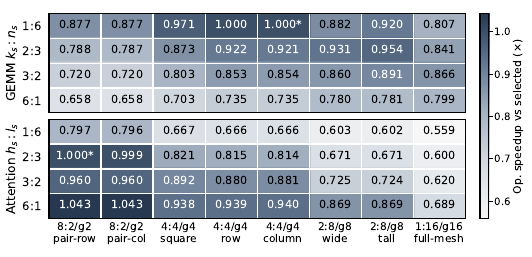}
    \caption{Two-level GEMM and attention layout sensitivity. Cells show mean paired operator speedup over ROAD's selected layout across 36 traces; asterisks mark that layout.}
    \label{fig:operator-layout-scan}
    \Description{Two-level GEMM and attention layout sensitivity.}
\end{figure}

Figure~\ref{fig:operator-layout-scan} reports mean paired operator speedup for four stack splits and eight channel layouts; ROAD reselects its execution plan for each cell while fixing the other operator's layout. GEMM's strongest region is in the upper middle: the \((1,6;4,4)\) row and column layouts both reach \(1.000\times\). GEMM sends each input \(K\)-partition to its \(N\)-shards and reduces partial outputs across \(K\). The \((1,6)\) stack split increases input fanout but avoids cross-stack \(K\) reduction; \((6,1)\) instead reaches only \(0.658\text{--}0.799\times\). The \(4{:}4\) channel split balances local fanout and reduction, while square's \(0.971\times\) at the same split factors shows that physical paths also matter. Attention's strongest cells are on the left, especially \((6,1;8,2)\) pair-row and pair-col at \(1.043\times\). Different heads execute independently, so assigning them to different stacks needs no cross-head merge; splitting one head's KV length instead distributes its query and requires softmax-state merges. At the selected \((2,3)\) stack split, raising \(l_c\) from 2 to 4, 8, and 16 lowers attention speedup from \(1.000\times\) to about \(0.82\times\), \(0.67\times\), and \(0.60\times\), respectively.

\noindent$\blacktriangleright$~{\bf Takeaway 5:} GEMM and attention favor different layouts: input fanout and aggregation costs differ across stack and channel levels.

\subsubsection{Hardware Resources:} 
\begin{figure}[!t]
    \centering
    \includegraphics[pagebox=cropbox,clip,width=\linewidth]{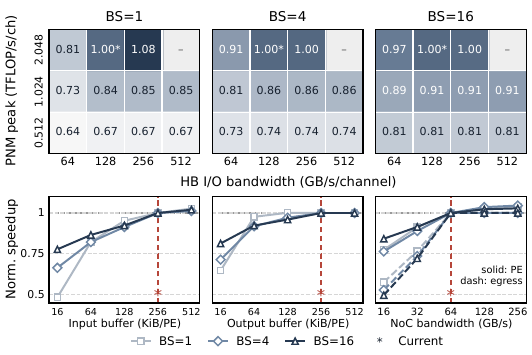}
    \caption{ROAD hardware sensitivity. Top: PNM compute and HB I/O; bottom: buffers and NoCs. Stars mark the current design; dashes mark candidates excluded by area screening.}
    \label{fig:road-hardware-sensitivity}
    \Description{ROAD sensitivity.}
\end{figure}

The upper panels of Figure~\ref{fig:road-hardware-sensitivity} vary PNM matrix throughput and HB I/O; speedups are relative to the current design. At the current \(2.048\) TFLOP/s per channel, doubling HB I/O from 128 to 256 GB/s improves speedup by \(8.3\%\) at \(B=1\) but by less than \(1\%\) at \(B=4,16\). At fixed 128 GB/s HB I/O, halving PNM throughput to \(1.024\) TFLOP/s lowers speedup to \(0.84\times\), \(0.86\times\), and \(0.91\times\) for \(B=1,4,16\), respectively. Larger batches are therefore less sensitive to PNM compute, even though wider HB I/O alone no longer helps; this matches their greater GPU work share in Figure~\ref{fig:dem-analysis}. The lower panels vary input/output buffers and the two NoCs individually. A 16-KiB input buffer reduces speedup to \(0.48\times\), \(0.66\times\), and \(0.78\times\) for \(B=1,4,16\); a 16-KiB output buffer also hurts, reaching \(0.65\times\) at \(B=1\). Small buffers constrain PNM tile sizes, whereas enlarging the current 256-KiB input or output buffers to 512 KiB yields at most \(2.7\%\). A separate weight/KV-buffer sweep shows at most \(0.5\%\) speedup change at 16--256 KiB versus 128 KiB. The model reuses an operand only if its entire weight shard or KV set fits; 512 KiB makes more sets reusable, but overlapping reads limit the \(B=16\) gain to \(1.5\%\). Reducing egress NoC bandwidth to 16 GB/s per link lowers speedup to \(0.50\text{--}0.58\times\) across batches, but widening it beyond 64 GB/s adds under \(0.04\%\). Doubling PE NoC bandwidth from 64 to 128 GB/s per link improves speedup by \(2.3\text{--}3.6\%\), easing operand forwarding and partial-result return.

\noindent$\blacktriangleright$~{\bf Takeaway 6:} Lower PNM compute hurts all batches, especially \(B=1\); extra HB I/O offers negligible gains at \(B=4,16\).

\noindent$\blacktriangleright$~{\bf Takeaway 7:} Small input/output buffers and narrow egress links sharply hurt performance; wider PE NoC links still help.

\subsubsection{Accuracy Across Datasets:} We apply selective refresh and delayed decoded-token cache reuse to Fast-dLLM and AdaBlock-dLLM. Table~\ref{tab:srr-accuracy} uses Fast-dLLM to compare refresh, reuse delay, and page size across three datasets. Against full refresh, selective refresh updates 25\%, 50\%, or 75\% of KV pages. Decoded-token cache reuse is disabled or delayed by one or two extra refinement steps (\(\delta=1,2\)). GSM8K reaches 78.77 with 75\% refresh and \(\delta=2\) at P4 or P8; HumanEval reaches 37.80 with 50\% refresh, no delayed reuse, and P8; MBPP reaches 32.60 with 25\% refresh and \(\delta=2\) at all three page sizes, tying full refresh. We select the top-scoring Fast-dLLM case for each dataset in this sweep, using P8 for page-size ties.

\begin{table}[!t]
  \centering
  \caption{Fast-dLLM accuracy with selective refresh and reuse.}
  \label{tab:srr-accuracy}
  \scriptsize
  \resizebox{\linewidth}{!}{%
  \begin{tabular}{|c|c|ccc|ccc|ccc|}
    \hline
    \multirow{2}{*}{{\bf Policy}}
    & \multirow{2}{*}{{\bf Ratio}}
    & \multicolumn{3}{c|}{{\bf GSM8K~(\(\uparrow\))}}
    & \multicolumn{3}{c|}{{\bf HumanEval~(\(\uparrow\))}}
    & \multicolumn{3}{c|}{{\bf MBPP~(\(\uparrow\))}} \\
    \cline{3-11}
    & & {\bf P4$^\dagger$} & {\bf P8} & {\bf P16}
      & {\bf P4} & {\bf P8} & {\bf P16}
      & {\bf P4} & {\bf P8} & {\bf P16} \\
    \hline
    \hline
    Full refresh & 100\%
      & \multicolumn{3}{c|}{77.41}
      & \multicolumn{3}{c|}{35.98}
      & \multicolumn{3}{c|}{{\bf 32.60}} \\
    \hline
    \multirow{3}{*}{Selective refresh}
      & 25\% & 75.51 & 75.74 & 75.89 & 34.15 & 34.76 & 34.76 & 32.00 & 31.60 & 32.00 \\
      & 50\% & 76.50 & 76.72 & 76.57 & 37.20 & {\bf 37.80} & 36.59 & 32.00 & 31.60 & 31.80 \\
      & 75\% & 78.54 & 78.32 & 78.39 & 34.76 & 35.98 & 35.98 & 31.80 & 31.80 & 32.20 \\
    \hline
    \multirow{3}{*}{+ \(\delta=1\)}
      & 25\% & 70.66 & 71.11 & 71.19 & 34.76 & 32.93 & 34.15 & 32.00 & 31.40 & 31.40 \\
      & 50\% & 74.00 & 73.62 & 74.60 & 32.93 & 31.71 & 32.32 & 30.40 & 30.20 & 30.60 \\
      & 75\% & 77.18 & 76.80 & 77.86 & 31.71 & 32.32 & 32.93 & 30.40 & 30.20 & 30.60 \\
    \hline
    \multirow{3}{*}{+ \(\delta=2\)}
      & 25\% & 72.02 & 72.55 & 73.46 & 37.20 & 37.20 & 35.98 & {\bf 32.60} & {\bf 32.60} & {\bf 32.60} \\
      & 50\% & 75.66 & 74.75 & 75.59 & 34.15 & 35.37 & 32.93 & 32.40 & 32.00 & 32.20 \\
      & 75\% & {\bf 78.77} & {\bf 78.77} & 77.33 & 34.15 & 34.15 & 34.15 & 32.00 & 32.20 & 32.00 \\
    \hline
  \end{tabular}
  }
  \vspace{0.5mm}
  \begin{minipage}{\linewidth}
    \scriptsize\raggedright
    $^\dagger$P\(x\) denotes a page size of \(x\) tokens. \(\delta\) denotes the number of additional refinement steps before decoded-token cache reuse.
  \end{minipage}
\end{table}

\subsection{Area, Power, and Thermal}\label{sec:ablation-power-thermal}
\subsubsection{Area:} Each stack has 16 channels on a $4\times4$ mesh (Table~\ref{tab:hardware-config}). Each channel uses 512 I/O pins per DRAM die at 0.5 Gb/s/pin~\cite{liHardwareSoftwareCodesign3DDRAMbased2026}. We synthesize the matrix, FP32 FPU, and online-softmax units RTL using ASAP7~\cite{clark2016ASAP77nm} and scale their areas to 12 nm. The matrix, FP32 FPU, and online-softmax units occupy 35.20, 4.86, and 0.62~mm$^2$/stack, respectively. HB controllers and I/O occupy approximately 9.60~mm$^2$/stack~\cite{liHardwareSoftwareCodesign3DDRAMbased2026}. Based on a 12-nm compiler-generated SRAM macro~\cite{mathur20213DSplitSRAM}, the per-PE input, weight, and output buffers (256, 128, and 256~KiB) occupy 3.84, 1.92, and 3.84~mm$^2$/stack, respectively. The PE and egress NoCs add 1.69 and 2.27~mm$^2$ in our DSENT models~\cite{sun2012DSENTTool}; four stack-side UCIe PHY footprints add 1.62~mm$^2$~\cite{ucie2024Spec2}.

\begin{figure}[!t]
    \centering
\includegraphics[pagebox=cropbox,clip,width=\linewidth]{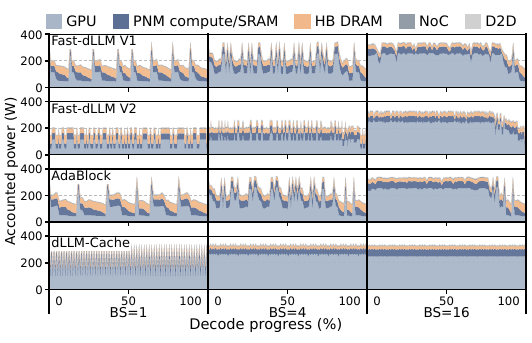}
    \caption{Modeled ROAD component power on GSM8K.}
    \label{fig:road-step-power}
    \Description{Modeled ROAD component power on GSM8K.}
\end{figure}

\subsubsection{Power:} GPU FP16 matrix, scalar, and modeled L2-transfer costs are 0.70~pJ/FLOP, 10.70~pJ/op, and 4.71~pJ/bit~\cite{antepara2025BenchmarkdrivenModels}. Fixed GPU power is 40~W, or 10\% of the A100's 400-W TDP~\cite{moDeepStackScalableAccurate2026,nvidia2020A100}. PNM matrix work, SRAM, and HB DRAM use 0.43~pJ/FLOP, 0.019~pJ/bit, and 0.66~pJ/bit~\cite{liHardwareSoftwareCodesign3DDRAMbased2026}; scalar work uses the matrix coefficient as a proxy. DSENT models NoC event and static energy with the Table~\ref{tab:hardware-config} configuration~\cite{sun2012DSENTTool}, while D2D uses 0.5~pJ/bit~\cite{ucie2024Spec2}. A four-die Ayna proxy~\cite{olgun2026UnderstandingPower} adds 7.44~W standby and 0.66~W refresh across six stacks.

Figure~\ref{fig:road-step-power} shows PNM compute and HB DRAM nearly matching GPU power for Fast-dLLM V2 at \(B=1\), while GPU power dominates at \(B=16\). Accordingly, ROAD's geometric-mean energy-efficiency gain over GPU-only in Figure~\ref{fig:overall-results} falls from \(2.03\times\) to \(1.13\times\) as larger batched GEMMs favor the GPU. H$^2$-LLM-like remains more energy-efficient for Fast-dLLM V2 at \(B=1,4\): its PNM-only mapping avoids GPU weight reads and D2D transfers that yield little speedup.

\subsubsection{Thermal:} We model a GPU and six HB-PNM stacks in a 2.5D package using HotSpot 7.0~\cite{huangHotSpotCompactThermal2006}. Each 80-mm$^2$ stack has one logic and four DRAM dies. Lacking per-stack counters, we assign the GPU power in Figure~\ref{fig:road-step-power} to the GPU and divide PNM, NoC, D2D, and HB-DRAM power evenly among stacks. We assume a 45\,$^\circ$C ambient, a 1.625-W/(m\,K) effective bonding-layer conductivity, and a 0.01-K/W cooling resistance~\cite{liHardwareSoftwareCodesign3DDRAMbased2026,panStratumSystemHardwareCoDesign2025b}. For a sustained-power bound, we hold the GPU, PNM-logic, and HB-DRAM maxima across 12 GSM8K traces together until steady state. The hottest GPU, logic, and DRAM regions reach 66.8, 63.0, and 62.1\,$^\circ$C, respectively; DRAM remains below the 85\,$^\circ$C limit used in prior work~\cite{liHardwareSoftwareCodesign3DDRAMbased2026}.

\subsection{Ablation Study}
\begin{figure}[!t]
    \centering
\includegraphics[pagebox=cropbox,clip,width=\linewidth]{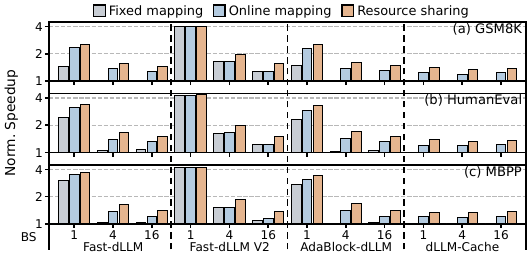}
    \caption{Online-mapping and resource-sharing ablation. Bars show speedup over GPU-only; the y-axis is logarithmic.}
    \label{fig:road-online-sharing-ablation}
    \Description{Three dataset panels compare GPU-normalized speedups for fixed mapping, online mapping without resource sharing, and full ROAD across four decoding methods and batch sizes of 1, 4, and 16.}
\end{figure}

Figure~\ref{fig:road-online-sharing-ablation} separates fixed HB-PNM mapping, online selection, and resource sharing on the same traces. Fixed mapping uses one calibrated GPU-access slot set per operator shape; online mapping also adapts channel modes and row or query splits, with PE sharing and flexible egress routing disabled. Full ROAD enables both sharing mechanisms. The geometric-mean speedup over GPU-only rises from \(1.36\times\) with fixed mapping to \(1.63\times\) with online mapping and \(1.86\times\) with resource sharing. Fast-dLLM V2 at \(B=1\) gains most of its speedup from fixed mapping, while dLLM-Cache matches GPU-only under fixed mapping and improves after online selection.

\section{Conclusion}
We present ROAD, a channel-granular GPU--HB-PNM framework for dLLM decoding. It fixes weight/KV placement and adapts channel modes and work splits. Its PE NoC forwards work to idle PEs, while its egress NoC routes GPU traffic. Across 36 cases on the same hardware, ROAD achieves geometric-mean speedups of \(1.86\times\), \(1.56\times\), and \(1.36\times\) and energy-efficiency gains of \(1.45\times\), \(1.28\times\), and \(1.05\times\) over GPU-only, Duplex-like, and H$^2$-LLM-like, respectively.

\bibliographystyle{ACM-Reference-Format}
\bibliography{refs}


\begin{thebibliography}{66}


\ifx \showCODEN    \undefined \def \showCODEN     #1{\unskip}     \fi
\ifx \showISBNx    \undefined \def \showISBNx     #1{\unskip}     \fi
\ifx \showISBNxiii \undefined \def \showISBNxiii  #1{\unskip}     \fi
\ifx \showISSN     \undefined \def \showISSN      #1{\unskip}     \fi
\ifx \showLCCN     \undefined \def \showLCCN      #1{\unskip}     \fi
\ifx \shownote     \undefined \def \shownote      #1{#1}          \fi
\ifx \showarticletitle \undefined \def \showarticletitle #1{#1}   \fi
\ifx \showURL      \undefined \def \showURL       {\relax}        \fi
\providecommand\bibfield[2]{#2}
\providecommand\bibinfo[2]{#2}
\providecommand\natexlab[1]{#1}
\providecommand\showeprint[2][]{arXiv:#2}
\makeatletter
\@ifundefined{NAT@parse@date}{}{\let\NAT@parse@date@orig\NAT@parse@date}
\@ifundefined{NAT@parse@date}{}{\def\NAT@parse@date#1#2#3#4#5#6@@{\NAT@parse@date@orig#1#2#3#4#5#6@@\def\NAT@tempyear{0000}\def\NAT@tempexlab{{?}}\ifx\NAT@year\NAT@tempyear\ifx\NAT@exlab\NAT@tempexlab\def\NAT@date{[n.\,d.]}\else\edef\NAT@date{[n.\,d.]\NAT@exlab}\fi\fi}}
\makeatother

\bibitem[Adhinarayanan et~al\mbox{.}(2025)]%
        {adhinarayananFoldedBanks3DStacked2025}
\bibfield{author}{\bibinfo{person}{Vignesh Adhinarayanan}, \bibinfo{person}{Bradford~M. Beckmann}, \bibinfo{person}{Wantong Li}, \bibinfo{person}{Mohammad Seyedzadeh}, \bibinfo{person}{Sergey Blagodurov}, \bibinfo{person}{Derrick Aguren}, {and} \bibinfo{person}{Hayden~Hyungdong Lee}.} \bibinfo{year}{2025}\natexlab{}.
\newblock \showarticletitle{Folded {{Banks}}: {{3D-Stacked HBM Design}} for {{Fine-Grained Random-Access Bandwidth}}}. In \bibinfo{booktitle}{\emph{Proceedings of the 52nd {{Annual International Symposium}} on {{Computer Architecture}}}}. \bibinfo{publisher}{ACM}, \bibinfo{address}{Tokyo Japan}, \bibinfo{pages}{1819--1833}.
\newblock
\showISBNx{979-8-4007-1261-6}
\href{https://doi.org/10.1145/3695053.3731111}{doi:\nolinkurl{10.1145/3695053.3731111}}


\bibitem[Antepara et~al\mbox{.}(2025)]%
        {antepara2025BenchmarkdrivenModels}
\bibfield{author}{\bibinfo{person}{Oscar Antepara}, \bibinfo{person}{Zhengji Zhao}, \bibinfo{person}{Brian Austin}, \bibinfo{person}{Nan Ding}, \bibinfo{person}{Leonid Oliker}, \bibinfo{person}{Nicholas~J. Wright}, {and} \bibinfo{person}{Samuel Williams}.} \bibinfo{year}{2025}\natexlab{}.
\newblock \showarticletitle{Benchmark-driven {{Models}} for {{Energy Analysis}} and {{Attribution}} of {{GPU-Accelerated Supercomputing}}}. In \bibinfo{booktitle}{\emph{Proceedings of the {{International Conference}} for {{High Performance Computing}}, {{Networking}}, {{Storage}} and {{Analysis}}}}. \bibinfo{publisher}{ACM}, \bibinfo{address}{St. Louis MO USA}, \bibinfo{pages}{888--904}.
\newblock
\showISBNx{979-8-4007-1466-5}
\href{https://doi.org/10.1145/3712285.3759815}{doi:\nolinkurl{10.1145/3712285.3759815}}


\bibitem[Arriola et~al\mbox{.}(2025)]%
        {arriola2025BlockDiffusion}
\bibfield{author}{\bibinfo{person}{Marianne Arriola}, \bibinfo{person}{Aaron Gokaslan}, \bibinfo{person}{Justin Chiu}, \bibinfo{person}{Zhihan Yang}, \bibinfo{person}{Zhixuan Qi}, \bibinfo{person}{Jiaqi Han}, \bibinfo{person}{Subham Sahoo}, {and} \bibinfo{person}{Volodymyr Kuleshov}.} \bibinfo{year}{2025}\natexlab{}.
\newblock \showarticletitle{Block {{Diffusion}}: {{Interpolating Between Autoregressive}} and {{Diffusion Language Models}}}. In \bibinfo{booktitle}{\emph{International {{Conference}} on {{Learning Representations}}}}.
\newblock
\urldef\tempurl%
\url{https://proceedings.iclr.cc/paper_files/paper/2025/hash/7ede97c3e082c6df10a8d6103a2eebd2-Abstract-Conference.html}
\showURL{%
\tempurl}


\bibitem[Austin et~al\mbox{.}(2021)]%
        {austinProgramSynthesis}
\bibfield{author}{\bibinfo{person}{Jacob Austin}, \bibinfo{person}{Augustus Odena}, \bibinfo{person}{Maxwell Nye}, \bibinfo{person}{Maarten Bosma}, \bibinfo{person}{Henryk Michalewski}, \bibinfo{person}{David Dohan}, \bibinfo{person}{Ellen Jiang}, \bibinfo{person}{Carrie Cai}, \bibinfo{person}{Michael Terry}, \bibinfo{person}{Quoc Le}, {and} \bibinfo{person}{Charles Sutton}.} \bibinfo{year}{2021}\natexlab{}.
\newblock \bibinfo{title}{Program {{Synthesis}} with {{Large Language Models}}}.
\newblock
\showeprint[arxiv]{2108.07732}
\href{https://doi.org/10.48550/arXiv.2108.07732}{doi:\nolinkurl{10.48550/arXiv.2108.07732}}


\bibitem[Beyne et~al\mbox{.}(2021)]%
        {beyne3DSoCIntegration2021}
\bibfield{author}{\bibinfo{person}{Eric Beyne}, \bibinfo{person}{Dragomir Milojevic}, \bibinfo{person}{Geert {Van der Plas}}, {and} \bibinfo{person}{Gerald Beyer}.} \bibinfo{year}{2021}\natexlab{}.
\newblock \showarticletitle{{{3D SoC}} integration, beyond 2.{{5D}} chiplets}. In \bibinfo{booktitle}{\emph{2021 {{IEEE International Electron Devices Meeting}} ({{IEDM}})}}. \bibinfo{pages}{3.6.1--3.6.4}.
\newblock
\href{https://doi.org/10.1109/IEDM19574.2021.9720614}{doi:\nolinkurl{10.1109/IEDM19574.2021.9720614}}


\bibitem[Bie et~al\mbox{.}(2025)]%
        {bie2025LLaDA20ScalingDiffusion}
\bibfield{author}{\bibinfo{person}{Tiwei Bie}, \bibinfo{person}{Maosong Cao}, \bibinfo{person}{Kun Chen}, \bibinfo{person}{Lun Du}, \bibinfo{person}{Mingliang Gong}, \bibinfo{person}{Zhuochen Gong}, \bibinfo{person}{Yanmei Gu}, \bibinfo{person}{Jiaqi Hu}, \bibinfo{person}{Zenan Huang}, \bibinfo{person}{Zhenzhong Lan}, \bibinfo{person}{Chengxi Li}, \bibinfo{person}{Chongxuan Li}, \bibinfo{person}{Jianguo Li}, \bibinfo{person}{Zehuan Li}, \bibinfo{person}{Huabin Liu}, \bibinfo{person}{Lin Liu}, \bibinfo{person}{Guoshan Lu}, \bibinfo{person}{Xiaocheng Lu}, \bibinfo{person}{Yuxin Ma}, \bibinfo{person}{Jianfeng Tan}, \bibinfo{person}{Lanning Wei}, \bibinfo{person}{Ji-Rong Wen}, \bibinfo{person}{Yipeng Xing}, \bibinfo{person}{Xiaolu Zhang}, \bibinfo{person}{Junbo Zhao}, \bibinfo{person}{Da Zheng}, \bibinfo{person}{Jun Zhou}, \bibinfo{person}{Junlin Zhou}, \bibinfo{person}{Zhanchao Zhou}, \bibinfo{person}{Liwang Zhu}, {and} \bibinfo{person}{Yihong Zhuang}.} \bibinfo{year}{2025}\natexlab{}.
\newblock \bibinfo{title}{{{LLaDA2}}.0: {{Scaling Up Diffusion Language Models}} to {{100B}}}.
\newblock
\showeprint[arxiv]{2512.15745}~[cs]
\href{https://doi.org/10.48550/arXiv.2512.15745}{doi:\nolinkurl{10.48550/arXiv.2512.15745}}


\bibitem[Chen et~al\mbox{.}(2021)]%
        {chen2021EvaluatingLarge}
\bibfield{author}{\bibinfo{person}{Mark Chen}, \bibinfo{person}{Jerry Tworek}, \bibinfo{person}{Heewoo Jun}, \bibinfo{person}{Qiming Yuan}, \bibinfo{person}{Henrique Ponde de~Oliveira Pinto}, \bibinfo{person}{Jared Kaplan}, \bibinfo{person}{Harri Edwards}, \bibinfo{person}{Yuri Burda}, \bibinfo{person}{Nicholas Joseph}, \bibinfo{person}{Greg Brockman}, \bibinfo{person}{Alex Ray}, \bibinfo{person}{Raul Puri}, \bibinfo{person}{Gretchen Krueger}, \bibinfo{person}{Michael Petrov}, \bibinfo{person}{Heidy Khlaaf}, \bibinfo{person}{Girish Sastry}, \bibinfo{person}{Pamela Mishkin}, \bibinfo{person}{Brooke Chan}, \bibinfo{person}{Scott Gray}, \bibinfo{person}{Nick Ryder}, \bibinfo{person}{Mikhail Pavlov}, \bibinfo{person}{Alethea Power}, \bibinfo{person}{Lukasz Kaiser}, \bibinfo{person}{Mohammad Bavarian}, \bibinfo{person}{Clemens Winter}, \bibinfo{person}{Philippe Tillet}, \bibinfo{person}{Felipe~Petroski Such}, \bibinfo{person}{Dave Cummings}, \bibinfo{person}{Matthias Plappert}, \bibinfo{person}{Fotios Chantzis}, \bibinfo{person}{Elizabeth Barnes}, \bibinfo{person}{Ariel {Herbert-Voss}}, \bibinfo{person}{William~Hebgen Guss}, \bibinfo{person}{Alex Nichol}, \bibinfo{person}{Alex Paino}, \bibinfo{person}{Nikolas Tezak}, \bibinfo{person}{Jie Tang}, \bibinfo{person}{Igor Babuschkin}, \bibinfo{person}{Suchir Balaji}, \bibinfo{person}{Shantanu Jain}, \bibinfo{person}{William Saunders}, \bibinfo{person}{Christopher Hesse}, \bibinfo{person}{Andrew~N. Carr}, \bibinfo{person}{Jan Leike}, \bibinfo{person}{Josh Achiam}, \bibinfo{person}{Vedant Misra}, \bibinfo{person}{Evan Morikawa}, \bibinfo{person}{Alec Radford}, \bibinfo{person}{Matthew Knight}, \bibinfo{person}{Miles Brundage}, \bibinfo{person}{Mira Murati}, \bibinfo{person}{Katie Mayer}, \bibinfo{person}{Peter Welinder}, \bibinfo{person}{Bob McGrew}, \bibinfo{person}{Dario Amodei}, \bibinfo{person}{Sam McCandlish}, \bibinfo{person}{Ilya Sutskever}, {and} \bibinfo{person}{Wojciech Zaremba}.} \bibinfo{year}{2021}\natexlab{}.
\newblock \bibinfo{title}{Evaluating {{Large Language Models Trained}} on {{Code}}}.
\newblock
\showeprint[arxiv]{2107.03374}~[cs.LG]
\href{https://doi.org/10.48550/arXiv.2107.03374}{doi:\nolinkurl{10.48550/arXiv.2107.03374}}


\bibitem[Cho et~al\mbox{.}(2025)]%
        {cho2025LibraPIMDynamic}
\bibfield{author}{\bibinfo{person}{Hyeongjun Cho}, \bibinfo{person}{Yoonho Jang}, \bibinfo{person}{Hyungi Kim}, \bibinfo{person}{Seongwook Kim}, \bibinfo{person}{Keewon Kwon}, \bibinfo{person}{Gwangsun Kim}, {and} \bibinfo{person}{Seokin Hong}.} \bibinfo{year}{2025}\natexlab{}.
\newblock \showarticletitle{{{LibraPIM}}: {{Dynamic Load Rebalancing}} to {{Maximize Utilization}} in {{PIM-Assisted LLM Inference Systems}}}. In \bibinfo{booktitle}{\emph{2025 34th {{International Conference}} on {{Parallel Architectures}} and {{Compilation Techniques}} ({{PACT}})}}. \bibinfo{pages}{43--56}.
\newblock
\href{https://doi.org/10.1109/PACT65351.2025.00016}{doi:\nolinkurl{10.1109/PACT65351.2025.00016}}


\bibitem[Clark et~al\mbox{.}(2016)]%
        {clark2016ASAP77nm}
\bibfield{author}{\bibinfo{person}{Lawrence~T. Clark}, \bibinfo{person}{Vinay Vashishtha}, \bibinfo{person}{Lucian Shifren}, \bibinfo{person}{Aditya Gujja}, \bibinfo{person}{Saurabh Sinha}, \bibinfo{person}{Brian Cline}, \bibinfo{person}{Chandarasekaran Ramamurthy}, {and} \bibinfo{person}{Greg Yeric}.} \bibinfo{year}{2016}\natexlab{}.
\newblock \showarticletitle{{{ASAP7}}: {{A}} 7-nm {{finFET}} predictive process design kit}.
\newblock \bibinfo{journal}{\emph{Microelectronics Journal}}  \bibinfo{volume}{53} (\bibinfo{year}{2016}), \bibinfo{pages}{105--115}.
\newblock
\href{https://doi.org/10.1016/j.mejo.2016.04.006}{doi:\nolinkurl{10.1016/j.mejo.2016.04.006}}


\bibitem[Cobbe et~al\mbox{.}(2021)]%
        {cobbe2021TrainingVerifiers}
\bibfield{author}{\bibinfo{person}{Karl Cobbe}, \bibinfo{person}{Vineet Kosaraju}, \bibinfo{person}{Mohammad Bavarian}, \bibinfo{person}{Mark Chen}, \bibinfo{person}{Heewoo Jun}, \bibinfo{person}{Lukasz Kaiser}, \bibinfo{person}{Matthias Plappert}, \bibinfo{person}{Jerry Tworek}, \bibinfo{person}{Jacob Hilton}, \bibinfo{person}{Reiichiro Nakano}, \bibinfo{person}{Christopher Hesse}, {and} \bibinfo{person}{John Schulman}.} \bibinfo{year}{2021}\natexlab{}.
\newblock \bibinfo{title}{Training {{Verifiers}} to {{Solve Math Word Problems}}}.
\newblock
\showeprint[arxiv]{2110.14168}~[cs.LG]
\href{https://doi.org/10.48550/arXiv.2110.14168}{doi:\nolinkurl{10.48550/arXiv.2110.14168}}


\bibitem[Devaux(2019)]%
        {devauxTrueProcessingMemory2019}
\bibfield{author}{\bibinfo{person}{Fabrice Devaux}.} \bibinfo{year}{2019}\natexlab{}.
\newblock \showarticletitle{The true {{Processing In Memory}} accelerator}. In \bibinfo{booktitle}{\emph{2019 {{IEEE Hot Chips}} 31 {{Symposium}} ({{HCS}})}}. \bibinfo{pages}{1--24}.
\newblock
\href{https://doi.org/10.1109/HOTCHIPS.2019.8875680}{doi:\nolinkurl{10.1109/HOTCHIPS.2019.8875680}}


\bibitem[Fu et~al\mbox{.}(2025)]%
        {fu2025H2EALHybridBonding}
\bibfield{author}{\bibinfo{person}{Zizhuo Fu}, \bibinfo{person}{Xiaotian Guo}, \bibinfo{person}{Wenxuan Zeng}, \bibinfo{person}{Shuzhang Zhong}, \bibinfo{person}{Yadong Zhang}, \bibinfo{person}{Peiyu Chen}, \bibinfo{person}{Runsheng Wang}, \bibinfo{person}{Le Ye}, {and} \bibinfo{person}{Meng Li}.} \bibinfo{year}{2025}\natexlab{}.
\newblock \showarticletitle{{{H2EAL}}: {{Hybrid-Bonding Architecture}} with {{Hybrid Sparse Attention}} for {{Efficient Long-Context LLM Inference}}}. In \bibinfo{booktitle}{\emph{2025 {{IEEE}}/{{ACM International Conference On Computer Aided Design}} ({{ICCAD}})}}. \bibinfo{pages}{1--9}.
\newblock
\href{https://doi.org/10.1109/ICCAD66269.2025.11240713}{doi:\nolinkurl{10.1109/ICCAD66269.2025.11240713}}


\bibitem[Han et~al\mbox{.}(2023)]%
        {han2023SSDLMSemiautoregressive}
\bibfield{author}{\bibinfo{person}{Xiaochuang Han}, \bibinfo{person}{Sachin Kumar}, {and} \bibinfo{person}{Yulia Tsvetkov}.} \bibinfo{year}{2023}\natexlab{}.
\newblock \showarticletitle{{{SSD-LM}}: {{Semi-autoregressive Simplex-based Diffusion Language Model}} for {{Text Generation}} and {{Modular Control}}}. In \bibinfo{booktitle}{\emph{Proceedings of the 61st {{Annual Meeting}} of the {{Association}} for {{Computational Linguistics}} ({{Volume}} 1: {{Long Papers}})}}. \bibinfo{publisher}{Association for Computational Linguistics}, \bibinfo{address}{Toronto, Canada}, \bibinfo{pages}{11575--11596}.
\newblock
\href{https://doi.org/10.18653/v1/2023.acl-long.647}{doi:\nolinkurl{10.18653/v1/2023.acl-long.647}}


\bibitem[He et~al\mbox{.}(2020)]%
        {heNewtonDRAMmakersAcceleratorinMemory2020a}
\bibfield{author}{\bibinfo{person}{Mingxuan He}, \bibinfo{person}{Choungki Song}, \bibinfo{person}{Ilkon Kim}, \bibinfo{person}{Chunseok Jeong}, \bibinfo{person}{Seho Kim}, \bibinfo{person}{Il Park}, \bibinfo{person}{Mithuna Thottethodi}, {and} \bibinfo{person}{T.~N. Vijaykumar}.} \bibinfo{year}{2020}\natexlab{}.
\newblock \showarticletitle{Newton: {{A DRAM-maker}}'s {{Accelerator-in-Memory}} ({{AiM}}) {{Architecture}} for {{Machine Learning}}}. In \bibinfo{booktitle}{\emph{2020 53rd {{Annual IEEE}}/{{ACM International Symposium}} on {{Microarchitecture}} ({{MICRO}})}}. \bibinfo{publisher}{IEEE}, \bibinfo{address}{Athens, Greece}, \bibinfo{pages}{372--385}.
\newblock
\showISBNx{978-1-7281-7383-2}
\href{https://doi.org/10.1109/MICRO50266.2020.00040}{doi:\nolinkurl{10.1109/MICRO50266.2020.00040}}


\bibitem[Heo et~al\mbox{.}(2024)]%
        {heoNeuPIMsNPUPIMHeterogeneous2024a}
\bibfield{author}{\bibinfo{person}{Guseul Heo}, \bibinfo{person}{Sangyeop Lee}, \bibinfo{person}{Jaehong Cho}, \bibinfo{person}{Hyunmin Choi}, \bibinfo{person}{Sanghyeon Lee}, \bibinfo{person}{Hyungkyu Ham}, \bibinfo{person}{Gwangsun Kim}, \bibinfo{person}{Divya Mahajan}, {and} \bibinfo{person}{Jongse Park}.} \bibinfo{year}{2024}\natexlab{}.
\newblock \showarticletitle{{{NeuPIMs}}: {{NPU-PIM Heterogeneous Acceleration}} for {{Batched LLM Inferencing}}}. In \bibinfo{booktitle}{\emph{Proceedings of the 29th {{ACM International Conference}} on {{Architectural Support}} for {{Programming Languages}} and {{Operating Systems}}, {{Volume}} 3}} \emph{(\bibinfo{series}{ASPLOS '24}, Vol.~\bibinfo{volume}{3})}. \bibinfo{publisher}{Association for Computing Machinery}, \bibinfo{address}{New York, NY, USA}, \bibinfo{pages}{722--737}.
\newblock
\showISBNx{979-8-4007-0386-7}
\href{https://doi.org/10.1145/3620666.3651380}{doi:\nolinkurl{10.1145/3620666.3651380}}


\bibitem[Huang et~al\mbox{.}(2006)]%
        {huangHotSpotCompactThermal2006}
\bibfield{author}{\bibinfo{person}{Wei Huang}, \bibinfo{person}{S. Ghosh}, \bibinfo{person}{S. Velusamy}, \bibinfo{person}{K. Sankaranarayanan}, \bibinfo{person}{K. Skadron}, {and} \bibinfo{person}{M.R. Stan}.} \bibinfo{year}{2006}\natexlab{}.
\newblock \showarticletitle{{{HotSpot}}: {{A Compact Thermal Modeling Methodology}} for {{Early-Stage VLSI Design}}}.
\newblock \bibinfo{journal}{\emph{IEEE Transactions on Very Large Scale Integration (VLSI) Systems}} \bibinfo{volume}{14}, \bibinfo{number}{5} (\bibinfo{year}{2006}), \bibinfo{pages}{501--513}.
\newblock
\href{https://doi.org/10.1109/TVLSI.2006.876103}{doi:\nolinkurl{10.1109/TVLSI.2006.876103}}


\bibitem[Jazbec et~al\mbox{.}(2026)]%
        {jazbec2026LearningUnmasking}
\bibfield{author}{\bibinfo{person}{Metod Jazbec}, \bibinfo{person}{Theo~X. Olausson}, \bibinfo{person}{Louis B{\'e}thune}, \bibinfo{person}{Pierre Ablin}, \bibinfo{person}{Michael Kirchhof}, \bibinfo{person}{Joao Monteiro}, \bibinfo{person}{Victor Guilherme~Turrisi da Costa}, \bibinfo{person}{Jason Ramapuram}, {and} \bibinfo{person}{Marco Cuturi}.} \bibinfo{year}{2026}\natexlab{}.
\newblock \showarticletitle{Learning {{Unmasking Policies}} for {{Diffusion Language Models}}}. In \bibinfo{booktitle}{\emph{{{ICLR}} 2026 2nd {{Workshop}} on {{Deep Generative Model}} in {{Machine Learning}}: {{Theory}}, {{Principle}} and {{Efficacy}}}}.
\newblock
\urldef\tempurl%
\url{https://openreview.net/forum?id=3aXoaet48C}
\showURL{%
\tempurl}


\bibitem[Jiang et~al\mbox{.}(2013)]%
        {jiang2013DetailedFlexible}
\bibfield{author}{\bibinfo{person}{Nan Jiang}, \bibinfo{person}{Daniel~U. Becker}, \bibinfo{person}{George Michelogiannakis}, \bibinfo{person}{James Balfour}, \bibinfo{person}{Brian Towles}, \bibinfo{person}{John Kim}, {and} \bibinfo{person}{William~J. Dally}.} \bibinfo{year}{2013}\natexlab{}.
\newblock \showarticletitle{A Detailed and Flexible Cycle-Accurate Network-on-Chip Simulator}. In \bibinfo{booktitle}{\emph{2013 IEEE International Symposium on Performance Analysis of Systems and Software (ISPASS)}}. \bibinfo{pages}{86--96}.
\newblock
\href{https://doi.org/10.1109/ISPASS.2013.6557149}{doi:\nolinkurl{10.1109/ISPASS.2013.6557149}}


\bibitem[Jiang et~al\mbox{.}(2026)]%
        {jiang2026D2CacheAccelerating}
\bibfield{author}{\bibinfo{person}{Yuchu Jiang}, \bibinfo{person}{Yue Cai}, \bibinfo{person}{Xiangzhong Luo}, \bibinfo{person}{Jiale Fu}, \bibinfo{person}{Jiarui Wang}, \bibinfo{person}{Chonghan Liu}, {and} \bibinfo{person}{Xu Yang}.} \bibinfo{year}{2026}\natexlab{}.
\newblock \showarticletitle{d$^2${Cache}: {{Accelerating Diffusion-Based LLMs}} via {{Dual Adaptive Caching}}}. In \bibinfo{booktitle}{\emph{The {{Fourteenth International Conference}} on {{Learning Representations}}}}.
\newblock
\urldef\tempurl%
\url{https://openreview.net/forum?id=SjInfpK5RM}
\showURL{%
\tempurl}


\bibitem[Ke et~al\mbox{.}(2020)]%
        {ke2020RecNMPAccelerating}
\bibfield{author}{\bibinfo{person}{Liu Ke}, \bibinfo{person}{Udit Gupta}, \bibinfo{person}{Benjamin~Youngjae Cho}, \bibinfo{person}{David Brooks}, \bibinfo{person}{Vikas Chandra}, \bibinfo{person}{Utku Diril}, \bibinfo{person}{Amin Firoozshahian}, \bibinfo{person}{Kim Hazelwood}, \bibinfo{person}{Bill Jia}, \bibinfo{person}{Hsien-Hsin~S. Lee}, \bibinfo{person}{Meng Li}, \bibinfo{person}{Bert Maher}, \bibinfo{person}{Dheevatsa Mudigere}, \bibinfo{person}{Maxim Naumov}, \bibinfo{person}{Martin Schatz}, \bibinfo{person}{Mikhail Smelyanskiy}, \bibinfo{person}{Xiaodong Wang}, \bibinfo{person}{Brandon Reagen}, \bibinfo{person}{Carole-Jean Wu}, \bibinfo{person}{Mark Hempstead}, {and} \bibinfo{person}{Xuan Zhang}.} \bibinfo{year}{2020}\natexlab{}.
\newblock \showarticletitle{{{RecNMP}}: {{Accelerating Personalized Recommendation}} with {{Near-Memory Processing}}}. In \bibinfo{booktitle}{\emph{2020 {{ACM}}/{{IEEE}} 47th {{Annual International Symposium}} on {{Computer Architecture}} ({{ISCA}})}}. \bibinfo{pages}{790--803}.
\newblock
\href{https://doi.org/10.1109/ISCA45697.2020.00070}{doi:\nolinkurl{10.1109/ISCA45697.2020.00070}}


\bibitem[Khan et~al\mbox{.}(2024)]%
        {khanLandscapeComputenearmemoryComputeinmemory2024a}
\bibfield{author}{\bibinfo{person}{Asif~Ali Khan}, \bibinfo{person}{Jo{\~a}o Paulo C.~De Lima}, \bibinfo{person}{Hamid Farzaneh}, {and} \bibinfo{person}{Jeronimo Castrillon}.} \bibinfo{year}{2024}\natexlab{}.
\newblock \bibinfo{title}{The {{Landscape}} of {{Compute-near-memory}} and {{Compute-in-memory}}: {{A Research}} and {{Commercial Overview}}}.
\newblock
\showeprint[arxiv]{2401.14428}~[cs]
\href{https://doi.org/10.48550/arXiv.2401.14428}{doi:\nolinkurl{10.48550/arXiv.2401.14428}}


\bibitem[Kim et~al\mbox{.}(2023)]%
        {kimSamsungPIMPNM2023}
\bibfield{author}{\bibinfo{person}{Jin~Hyun Kim}, \bibinfo{person}{Yuhwan Ro}, \bibinfo{person}{Jinin So}, \bibinfo{person}{Sukhan Lee}, \bibinfo{person}{Shin-haeng Kang}, \bibinfo{person}{YeonGon Cho}, \bibinfo{person}{Hyeonsu Kim}, \bibinfo{person}{Byeongho Kim}, \bibinfo{person}{Kyungsoo Kim}, \bibinfo{person}{Sangsoo Park}, \bibinfo{person}{Jin-Seong Kim}, \bibinfo{person}{Sanghoon Cha}, \bibinfo{person}{Won-Jo Lee}, \bibinfo{person}{Jin Jung}, \bibinfo{person}{Jong-Geon Lee}, \bibinfo{person}{Jieun Lee}, \bibinfo{person}{JoonHo Song}, \bibinfo{person}{Seungwon Lee}, \bibinfo{person}{Jeonghyeon Cho}, \bibinfo{person}{Jaehoon Yu}, {and} \bibinfo{person}{Kyomin Sohn}.} \bibinfo{year}{2023}\natexlab{}.
\newblock \showarticletitle{Samsung {{PIM}}/{{PNM}} for {{Transformer Based AI}} : {{Energy Efficiency}} on {{PIM}}/{{PNM Cluster}}}. In \bibinfo{booktitle}{\emph{2023 {{IEEE Hot Chips}} 35 {{Symposium}} ({{HCS}})}}. \bibinfo{pages}{1--31}.
\newblock
\href{https://doi.org/10.1109/HCS59251.2023.10254711}{doi:\nolinkurl{10.1109/HCS59251.2023.10254711}}


\bibitem[Kwon et~al\mbox{.}(2022)]%
        {kwonSystemArchitectureSoftware2022}
\bibfield{author}{\bibinfo{person}{Yongkee Kwon}, \bibinfo{person}{Kornijcuk Vladimir}, \bibinfo{person}{Nahsung Kim}, \bibinfo{person}{Woojae Shin}, \bibinfo{person}{Jongsoon Won}, \bibinfo{person}{Minkyu Lee}, \bibinfo{person}{Hyunha Joo}, \bibinfo{person}{Haerang Choi}, \bibinfo{person}{Guhyun Kim}, \bibinfo{person}{Byeongju An}, \bibinfo{person}{Jeongbin Kim}, \bibinfo{person}{Jaewook Lee}, \bibinfo{person}{Ilkon Kim}, \bibinfo{person}{Jaehan Park}, \bibinfo{person}{Chanwook Park}, \bibinfo{person}{Yosub Song}, \bibinfo{person}{Byeongsu Yang}, \bibinfo{person}{Hyungdeok Lee}, \bibinfo{person}{Seho Kim}, \bibinfo{person}{Daehan Kwon}, \bibinfo{person}{Seongju Lee}, \bibinfo{person}{Kyuyoung Kim}, \bibinfo{person}{Sanghoon Oh}, \bibinfo{person}{Joonhong Park}, \bibinfo{person}{Gimoon Hong}, \bibinfo{person}{Dongyoon Ka}, \bibinfo{person}{Kyudong Hwang}, \bibinfo{person}{Jeongje Park}, \bibinfo{person}{Kyeongpil Kang}, \bibinfo{person}{Jungyeon Kim}, \bibinfo{person}{Junyeol Jeon}, \bibinfo{person}{Myeongjun Lee}, \bibinfo{person}{Minyoung Shin}, \bibinfo{person}{Minhwan Shin}, \bibinfo{person}{Jaekyung Cha}, \bibinfo{person}{Changson Jung}, \bibinfo{person}{Kijoon Chang}, \bibinfo{person}{Chunseok Jeong}, \bibinfo{person}{Euicheol Lim}, \bibinfo{person}{Il Park}, \bibinfo{person}{Junhyun Chun}, {and} \bibinfo{person}{Sk Hynix}.} \bibinfo{year}{2022}\natexlab{}.
\newblock \showarticletitle{System {{Architecture}} and {{Software Stack}} for {{GDDR6-AiM}}}. In \bibinfo{booktitle}{\emph{2022 {{IEEE Hot Chips}} 34 {{Symposium}} ({{HCS}})}}. \bibinfo{pages}{1--25}.
\newblock
\href{https://doi.org/10.1109/HCS55958.2022.9895629}{doi:\nolinkurl{10.1109/HCS55958.2022.9895629}}


\bibitem[Lee et~al\mbox{.}(2021)]%
        {leeHardwareArchitectureSoftware2021a}
\bibfield{author}{\bibinfo{person}{Sukhan Lee}, \bibinfo{person}{Shin-haeng Kang}, \bibinfo{person}{Jaehoon Lee}, \bibinfo{person}{Hyeonsu Kim}, \bibinfo{person}{Eojin Lee}, \bibinfo{person}{Seungwoo Seo}, \bibinfo{person}{Hosang Yoon}, \bibinfo{person}{Seungwon Lee}, \bibinfo{person}{Kyounghwan Lim}, \bibinfo{person}{Hyunsung Shin}, \bibinfo{person}{Jinhyun Kim}, \bibinfo{person}{O Seongil}, \bibinfo{person}{Anand Iyer}, \bibinfo{person}{David Wang}, \bibinfo{person}{Kyomin Sohn}, {and} \bibinfo{person}{Nam~Sung Kim}.} \bibinfo{year}{2021}\natexlab{}.
\newblock \showarticletitle{Hardware {{Architecture}} and {{Software Stack}} for {{PIM Based}} on {{Commercial DRAM Technology}} : {{Industrial Product}}}. In \bibinfo{booktitle}{\emph{2021 {{ACM}}/{{IEEE}} 48th {{Annual International Symposium}} on {{Computer Architecture}} ({{ISCA}})}}. \bibinfo{pages}{43--56}.
\newblock
\href{https://doi.org/10.1109/ISCA52012.2021.00013}{doi:\nolinkurl{10.1109/ISCA52012.2021.00013}}


\bibitem[Li et~al\mbox{.}(2026a)]%
        {liFullStackPerformanceEvaluation2026a}
\bibfield{author}{\bibinfo{person}{Cong Li}, \bibinfo{person}{Chenhao Xue}, \bibinfo{person}{Yi Ren}, \bibinfo{person}{Xiping Dong}, \bibinfo{person}{Yu Cheng}, \bibinfo{person}{Yinbo Hu}, \bibinfo{person}{Fujun Bai}, \bibinfo{person}{Yixin Guo}, \bibinfo{person}{Xiping Jiang}, \bibinfo{person}{Qiang Wu}, \bibinfo{person}{Zhi Yang}, \bibinfo{person}{Zhe Cheng}, \bibinfo{person}{Yuan Xie}, {and} \bibinfo{person}{Guangyu Sun}.} \bibinfo{year}{2026}\natexlab{a}.
\newblock \bibinfo{title}{A {{Full-Stack Performance Evaluation Infrastructure}} for {{3D-DRAM-based LLM Accelerators}}}.
\newblock
\showeprint[arxiv]{2604.08044}~[cs]
\href{https://doi.org/10.48550/arXiv.2604.08044}{doi:\nolinkurl{10.48550/arXiv.2604.08044}}


\bibitem[Li et~al\mbox{.}(2025c)]%
        {liH2LLMHardwareDataflow2025}
\bibfield{author}{\bibinfo{person}{Cong Li}, \bibinfo{person}{Yihan Yin}, \bibinfo{person}{Xintong Wu}, \bibinfo{person}{Jingchen Zhu}, \bibinfo{person}{Zhutianya Gao}, \bibinfo{person}{Dimin Niu}, \bibinfo{person}{Qiang Wu}, \bibinfo{person}{Xin Si}, \bibinfo{person}{Yuan Xie}, \bibinfo{person}{Chen Zhang}, {and} \bibinfo{person}{Guangyu Sun}.} \bibinfo{year}{2025}\natexlab{c}.
\newblock \showarticletitle{H{\textsuperscript{2}} -{{LLM}}: {{Hardware-Dataflow Co-Exploration}} for {{Heterogeneous Hybrid-Bonding-based Low-Batch LLM Inference}}}. In \bibinfo{booktitle}{\emph{Proceedings of the 52nd {{Annual International Symposium}} on {{Computer Architecture}}}}. \bibinfo{publisher}{ACM}, \bibinfo{address}{Tokyo Japan}, \bibinfo{pages}{194--210}.
\newblock
\showISBNx{979-8-4007-1261-6}
\href{https://doi.org/10.1145/3695053.3731008}{doi:\nolinkurl{10.1145/3695053.3731008}}


\bibitem[Li et~al\mbox{.}(2026b)]%
        {liHardwareSoftwareCodesign3DDRAMbased2026}
\bibfield{author}{\bibinfo{person}{Cong Li}, \bibinfo{person}{Yihan Yin}, \bibinfo{person}{Chenhao Xue}, \bibinfo{person}{Zhao Wang}, \bibinfo{person}{Fujun Bai}, \bibinfo{person}{Yixin Guo}, \bibinfo{person}{Xiping Jiang}, \bibinfo{person}{Qiang Wu}, \bibinfo{person}{Yuan Xie}, {and} \bibinfo{person}{Guangyu Sun}.} \bibinfo{year}{2026}\natexlab{b}.
\newblock \bibinfo{title}{Hardware-{{Software Co-design}} for {{3D-DRAM-based LLM Serving Accelerator}}}.
\newblock
\showeprint[arxiv]{2603.04797}~[cs]
\href{https://doi.org/10.48550/arXiv.2603.04797}{doi:\nolinkurl{10.48550/arXiv.2603.04797}}


\bibitem[Li et~al\mbox{.}(2024)]%
        {liSpecPIMAcceleratingSpeculative2024a}
\bibfield{author}{\bibinfo{person}{Cong Li}, \bibinfo{person}{Zhe Zhou}, \bibinfo{person}{Size Zheng}, \bibinfo{person}{Jiaxi Zhang}, \bibinfo{person}{Yun Liang}, {and} \bibinfo{person}{Guangyu Sun}.} \bibinfo{year}{2024}\natexlab{}.
\newblock \showarticletitle{{{SpecPIM}}: {{Accelerating Speculative Inference}} on {{PIM-Enabled System}} via {{Architecture-Dataflow Co-Exploration}}}. In \bibinfo{booktitle}{\emph{Proceedings of the 29th {{ACM International Conference}} on {{Architectural Support}} for {{Programming Languages}} and {{Operating Systems}}, {{Volume}} 3}} \emph{(\bibinfo{series}{ASPLOS '24}, Vol.~\bibinfo{volume}{3})}. \bibinfo{publisher}{Association for Computing Machinery}, \bibinfo{address}{New York, NY, USA}, \bibinfo{pages}{950--965}.
\newblock
\showISBNx{979-8-4007-0386-7}
\href{https://doi.org/10.1145/3620666.3651352}{doi:\nolinkurl{10.1145/3620666.3651352}}


\bibitem[Li et~al\mbox{.}(2025b)]%
        {liCompAirSynergizingComplementary2025}
\bibfield{author}{\bibinfo{person}{Hongyi Li}, \bibinfo{person}{Songchen Ma}, \bibinfo{person}{Huanyu Qu}, \bibinfo{person}{Weihao Zhang}, \bibinfo{person}{Jia Chen}, \bibinfo{person}{Junfeng Lin}, \bibinfo{person}{Fengbin Tu}, {and} \bibinfo{person}{Rong Zhao}.} \bibinfo{year}{2025}\natexlab{b}.
\newblock \bibinfo{title}{{{CompAir}}: {{Synergizing Complementary PIMs}} and {{In-Transit NoC Computation}} for {{Efficient LLM Acceleration}}}.
\newblock
\showeprint[arxiv]{2509.13710}~[cs]
\href{https://doi.org/10.48550/arXiv.2509.13710}{doi:\nolinkurl{10.48550/arXiv.2509.13710}}


\bibitem[Li et~al\mbox{.}(2025a)]%
        {liORCHESOrchestratedTestTimeComputebased2025}
\bibfield{author}{\bibinfo{person}{Sixu Li}, \bibinfo{person}{Yuzhou Chen}, \bibinfo{person}{Chaojian Li}, \bibinfo{person}{Yonggan Fu}, \bibinfo{person}{Zheng Wang}, \bibinfo{person}{Zhongzhi Yu}, \bibinfo{person}{Haoran You}, \bibinfo{person}{Zhifan Ye}, \bibinfo{person}{Wei Zhou}, \bibinfo{person}{Yongan Zhang}, {and} \bibinfo{person}{Yingyan~(Celine) Lin}.} \bibinfo{year}{2025}\natexlab{a}.
\newblock \showarticletitle{ORCHES: Orchestrated Test-Time-Compute-based {LLM} Reasoning on Collaborative {GPU}-{PIM} HEterogeneous System}. In \bibinfo{booktitle}{\emph{Proceedings of the 2025 58th IEEE/ACM International Symposium on Microarchitecture}}. \bibinfo{publisher}{ACM}, \bibinfo{address}{Seoul Korea}, \bibinfo{pages}{476--489}.
\newblock
\showISBNx{979-8-4007-1573-0}
\href{https://doi.org/10.1145/3725843.3756039}{doi:\nolinkurl{10.1145/3725843.3756039}}


\bibitem[Liu et~al\mbox{.}(2025)]%
        {liuSequentialDiffusionLanguage2025}
\bibfield{author}{\bibinfo{person}{Yangzhou Liu}, \bibinfo{person}{Yue Cao}, \bibinfo{person}{Hao Li}, \bibinfo{person}{Gen Luo}, \bibinfo{person}{Zhe Chen}, \bibinfo{person}{Weiyun Wang}, \bibinfo{person}{Xiaobo Liang}, \bibinfo{person}{Biqing Qi}, \bibinfo{person}{Lijun Wu}, \bibinfo{person}{Changyao Tian}, \bibinfo{person}{Yanting Zhang}, \bibinfo{person}{Yuqiang Li}, \bibinfo{person}{Tong Lu}, \bibinfo{person}{Yu Qiao}, \bibinfo{person}{Jifeng Dai}, {and} \bibinfo{person}{Wenhai Wang}.} \bibinfo{year}{2025}\natexlab{}.
\newblock \bibinfo{title}{Sequential {{Diffusion Language Models}}}.
\newblock
\showeprint[arxiv]{2509.24007}~[cs]
\href{https://doi.org/10.48550/arXiv.2509.24007}{doi:\nolinkurl{10.48550/arXiv.2509.24007}}


\bibitem[Liu et~al\mbox{.}(2026)]%
        {liu2026DLLMCacheAccelerating}
\bibfield{author}{\bibinfo{person}{Zhiyuan Liu}, \bibinfo{person}{Yicun Yang}, \bibinfo{person}{Yaojie Zhang}, \bibinfo{person}{Junjie Chen}, \bibinfo{person}{Chang Zou}, \bibinfo{person}{Qingyan Wei}, \bibinfo{person}{Shaobo Wang}, \bibinfo{person}{Yichen Zhu}, {and} \bibinfo{person}{Linfeng Zhang}.} \bibinfo{year}{2026}\natexlab{}.
\newblock \showarticletitle{{{dLLM-Cache}}: {{Accelerating Diffusion Large Language Models}} with {{Adaptive Caching}}}. In \bibinfo{booktitle}{\emph{Forty-third {{International Conference}} on {{Machine Learning}}}}.
\newblock
\urldef\tempurl%
\url{https://openreview.net/forum?id=guLrgDb2jB}
\showURL{%
\tempurl}


\bibitem[Lu et~al\mbox{.}(2026)]%
        {lu2026AdaBlockdLLMSemanticAware}
\bibfield{author}{\bibinfo{person}{Guanxi Lu}, \bibinfo{person}{Hao~Mark Chen}, \bibinfo{person}{Yuto Karashima}, \bibinfo{person}{Zhican Wang}, \bibinfo{person}{Daichi Fujiki}, {and} \bibinfo{person}{Hongxiang Fan}.} \bibinfo{year}{2026}\natexlab{}.
\newblock \showarticletitle{{{AdaBlock-dLLM}}: {{Semantic-Aware Diffusion LLM Inference}} via {{Adaptive Block Size}}}. In \bibinfo{booktitle}{\emph{The {{Fourteenth International Conference}} on {{Learning Representations}}}}.
\newblock
\urldef\tempurl%
\url{https://openreview.net/forum?id=0Cv9PwL7cI}
\showURL{%
\tempurl}


\bibitem[Luo et~al\mbox{.}(2023)]%
        {luo2023Ramulator20}
\bibfield{author}{\bibinfo{person}{Haocong Luo}, \bibinfo{person}{Yahya~Can Tu{\u g}rul}, \bibinfo{person}{F.~Nisa Bostanc{\i}}, \bibinfo{person}{Ataberk Olgun}, \bibinfo{person}{A.~Giray Ya{\u g}l{\i}k{\c c}{\i}}, {and} \bibinfo{person}{Onur Mutlu}.} \bibinfo{year}{2023}\natexlab{}.
\newblock \bibinfo{title}{Ramulator 2.0: {{A Modern}}, {{Modular}}, and {{Extensible DRAM Simulator}}}.
\newblock
\showeprint[arxiv]{2308.11030}~[cs.AR]
\href{https://doi.org/10.48550/arXiv.2308.11030}{doi:\nolinkurl{10.48550/arXiv.2308.11030}}


\bibitem[Luo et~al\mbox{.}(2026)]%
        {luo2026DSBDynamic}
\bibfield{author}{\bibinfo{person}{Lizhuo Luo}, \bibinfo{person}{Shenggui Li}, \bibinfo{person}{Yonggang Wen}, {and} \bibinfo{person}{Tianwei Zhang}.} \bibinfo{year}{2026}\natexlab{}.
\newblock \bibinfo{title}{{{DSB}}: {{Dynamic Sliding Block Scheduling}} for {{Diffusion LLMs}}}.
\newblock
\href{https://doi.org/10.48550/ARXIV.2602.05992}{doi:\nolinkurl{10.48550/ARXIV.2602.05992}}


\bibitem[Ma et~al\mbox{.}(2026)]%
        {ma2026DiffusionDiffusionReclaiming}
\bibfield{author}{\bibinfo{person}{Linrui Ma}, \bibinfo{person}{Yufei Cui}, \bibinfo{person}{Kai Han}, {and} \bibinfo{person}{Yunhe Wang}.} \bibinfo{year}{2026}\natexlab{}.
\newblock \bibinfo{title}{Diffusion {{In Diffusion}}: {{Reclaiming Global Coherence}} in {{Semi-Autoregressive Diffusion}}}.
\newblock
\showeprint[arxiv]{2601.13599}~[cs]
\href{https://doi.org/10.48550/arXiv.2601.13599}{doi:\nolinkurl{10.48550/arXiv.2601.13599}}


\bibitem[Ma et~al\mbox{.}(2025)]%
        {ma2025DKVCacheCache}
\bibfield{author}{\bibinfo{person}{Xinyin Ma}, \bibinfo{person}{Runpeng Yu}, \bibinfo{person}{Gongfan Fang}, {and} \bibinfo{person}{Xinchao Wang}.} \bibinfo{year}{2025}\natexlab{}.
\newblock \showarticletitle{{{dKV-Cache}}: {{The Cache}} for {{Diffusion Language Models}}}. In \bibinfo{booktitle}{\emph{The {{Thirty-ninth Annual Conference}} on {{Neural Information Processing Systems}}}}.
\newblock
\urldef\tempurl%
\url{https://openreview.net/forum?id=Gppo2JImHs}
\showURL{%
\tempurl}


\bibitem[Ma et~al\mbox{.}(2024)]%
        {maEfficientDiffusionModels2024}
\bibfield{author}{\bibinfo{person}{Zhiyuan Ma}, \bibinfo{person}{Yuzhu Zhang}, \bibinfo{person}{Guoli Jia}, \bibinfo{person}{Liangliang Zhao}, \bibinfo{person}{Yichao Ma}, \bibinfo{person}{Mingjie Ma}, \bibinfo{person}{Gaofeng Liu}, \bibinfo{person}{Kaiyan Zhang}, \bibinfo{person}{Jianjun Li}, {and} \bibinfo{person}{Bowen Zhou}.} \bibinfo{year}{2024}\natexlab{}.
\newblock \bibinfo{title}{Efficient {{Diffusion Models}}: {{A Comprehensive Survey}} from {{Principles}} to {{Practices}}}.
\newblock
\showeprint[arxiv]{2410.11795}~[cs]
\href{https://doi.org/10.48550/arXiv.2410.11795}{doi:\nolinkurl{10.48550/arXiv.2410.11795}}


\bibitem[Mathur et~al\mbox{.}(2021)]%
        {mathur20213DSplitSRAM}
\bibfield{author}{\bibinfo{person}{R. Mathur}, \bibinfo{person}{M. Bhargava}, \bibinfo{person}{H. Perry}, \bibinfo{person}{A. Cestero}, \bibinfo{person}{F. Frederick}, \bibinfo{person}{S. Hung}, \bibinfo{person}{C. Chao}, \bibinfo{person}{D. Smith}, \bibinfo{person}{D. Fisher}, \bibinfo{person}{N. Robson}, \bibinfo{person}{X. Xu}, \bibinfo{person}{P. Chandupatla}, \bibinfo{person}{R. Balachandran}, \bibinfo{person}{S. Sinha}, \bibinfo{person}{B. Cline}, {and} \bibinfo{person}{J.~P. Kulkarni}.} \bibinfo{year}{2021}\natexlab{}.
\newblock \showarticletitle{{{3D-Split SRAM}}: {{Enabling Generational Gains}} in {{Advanced CMOS}}}. In \bibinfo{booktitle}{\emph{2021 {{IEEE Custom Integrated Circuits Conference}} ({{CICC}})}}. \bibinfo{publisher}{IEEE}, \bibinfo{address}{Austin, TX, USA}, \bibinfo{pages}{1--2}.
\newblock
\showISBNx{978-1-7281-7581-2}
\href{https://doi.org/10.1109/CICC51472.2021.9431528}{doi:\nolinkurl{10.1109/CICC51472.2021.9431528}}


\bibitem[Mo et~al\mbox{.}(2026)]%
        {moDeepStackScalableAccurate2026}
\bibfield{author}{\bibinfo{person}{Zhiwen Mo}, \bibinfo{person}{Guoyu Li}, \bibinfo{person}{Hao~Mark Chen}, \bibinfo{person}{Yu Cheng}, \bibinfo{person}{Zhengju Tang}, \bibinfo{person}{Qianzhou Wang}, \bibinfo{person}{Lei Wang}, \bibinfo{person}{Shuang Liang}, \bibinfo{person}{Lingxiao Ma}, \bibinfo{person}{Xianqi Zhou}, \bibinfo{person}{Yuxiao Guo}, \bibinfo{person}{Wayne Luk}, \bibinfo{person}{Jilong Xue}, {and} \bibinfo{person}{Hongxiang Fan}.} \bibinfo{year}{2026}\natexlab{}.
\newblock \bibinfo{title}{{{DeepStack}}: {{Scalable}} and {{Accurate Design Space Exploration}} for {{Distributed 3D-Stacked AI Accelerators}}}.
\newblock
\showeprint[arxiv]{2604.04750}~[cs]
\href{https://doi.org/10.48550/arXiv.2604.04750}{doi:\nolinkurl{10.48550/arXiv.2604.04750}}


\bibitem[Mutlu et~al\mbox{.}(2025)]%
        {mutluModernPrimerProcessing2025}
\bibfield{author}{\bibinfo{person}{Onur Mutlu}, \bibinfo{person}{Saugata Ghose}, \bibinfo{person}{Juan {G{\'o}mez-Luna}}, \bibinfo{person}{Rachata Ausavarungnirun}, \bibinfo{person}{Mohammad Sadrosadati}, {and} \bibinfo{person}{Geraldo~F. Oliveira}.} \bibinfo{year}{2025}\natexlab{}.
\newblock \bibinfo{title}{A {{Modern Primer}} on {{Processing}} in {{Memory}}}.
\newblock
\showeprint[arxiv]{2012.03112}~[cs]
\href{https://doi.org/10.48550/arXiv.2012.03112}{doi:\nolinkurl{10.48550/arXiv.2012.03112}}


\bibitem[Nie et~al\mbox{.}(2026)]%
        {nie2025LargeLanguageDiffusion}
\bibfield{author}{\bibinfo{person}{Shen Nie}, \bibinfo{person}{Fengqi Zhu}, \bibinfo{person}{Zebin You}, \bibinfo{person}{Xiaolu Zhang}, \bibinfo{person}{Jingyang Ou}, \bibinfo{person}{Jun Hu}, \bibinfo{person}{Jun Zhou}, \bibinfo{person}{Yankai Lin}, \bibinfo{person}{Ji-Rong Wen}, {and} \bibinfo{person}{Chongxuan Li}.} \bibinfo{year}{2026}\natexlab{}.
\newblock \bibinfo{title}{Large {{Language Diffusion Models}}}.
\newblock
\showeprint[arxiv]{2502.09992}~[cs]
\href{https://doi.org/10.48550/arXiv.2502.09992}{doi:\nolinkurl{10.48550/arXiv.2502.09992}}


\bibitem[Niu et~al\mbox{.}(2022)]%
        {niu184QPS64MbMm23D2022}
\bibfield{author}{\bibinfo{person}{Dimin Niu}, \bibinfo{person}{Shuangchen Li}, \bibinfo{person}{Yuhao Wang}, \bibinfo{person}{Wei Han}, \bibinfo{person}{Zhe Zhang}, \bibinfo{person}{Yijin Guan}, \bibinfo{person}{Tianchan Guan}, \bibinfo{person}{Fei Sun}, \bibinfo{person}{Fei Xue}, \bibinfo{person}{Lide Duan}, \bibinfo{person}{Yuanwei Fang}, \bibinfo{person}{Hongzhong Zheng}, \bibinfo{person}{Xiping Jiang}, \bibinfo{person}{Song Wang}, \bibinfo{person}{Fengguo Zuo}, \bibinfo{person}{Yubing Wang}, \bibinfo{person}{Bing Yu}, \bibinfo{person}{Qiwei Ren}, {and} \bibinfo{person}{Yuan Xie}.} \bibinfo{year}{2022}\natexlab{}.
\newblock \showarticletitle{{{184QPS}}/{{W 64Mb}}/{{mm23D Logic-to-DRAM Hybrid Bonding}} with {{Process-Near-Memory Engine}} for {{Recommendation System}}}. In \bibinfo{booktitle}{\emph{2022 {{IEEE International Solid-State Circuits Conference}} ({{ISSCC}})}}, Vol.~\bibinfo{volume}{65}. \bibinfo{pages}{1--3}.
\newblock
\href{https://doi.org/10.1109/ISSCC42614.2022.9731694}{doi:\nolinkurl{10.1109/ISSCC42614.2022.9731694}}


\bibitem[{NVIDIA}(2020)]%
        {nvidia2020A100}
\bibfield{author}{\bibinfo{person}{{NVIDIA}}.} \bibinfo{year}{2020}\natexlab{}.
\newblock \bibinfo{booktitle}{\emph{{NVIDIA A100 Tensor Core GPU Architecture}}}.
\newblock \bibinfo{type}{White paper}. \bibinfo{institution}{NVIDIA Corporation}.
\newblock
\urldef\tempurl%
\url{https://www.nvidia.com/content/dam/en-zz/Solutions/Data-Center/nvidia-ampere-architecture-whitepaper.pdf}
\showURL{%
\tempurl}


\bibitem[Olgun et~al\mbox{.}(2026)]%
        {olgun2026UnderstandingPower}
\bibfield{author}{\bibinfo{person}{Ataberk Olgun}, \bibinfo{person}{Spiros Galanopoulos}, \bibinfo{person}{Andreas~Kosmas Kakolyris}, \bibinfo{person}{{\.I}smail~Emir Y{\"u}ksel}, \bibinfo{person}{Haocong Luo}, \bibinfo{person}{F.~Nisa Bostanc{\i}}, {and} \bibinfo{person}{Onur Mutlu}.} \bibinfo{year}{2026}\natexlab{}.
\newblock \bibinfo{title}{Understanding the {{Power Consumption}} of {{Modern High Bandwidth Memory}}: {{Experimental Analysis}} and {{Modeling Using Real HBM2 DRAM Chips}}}.
\newblock
\showeprint[arxiv]{2610.14244}~[cs.AR]
\href{https://doi.org/10.48550/arXiv.2610.14244}{doi:\nolinkurl{10.48550/arXiv.2610.14244}}


\bibitem[Pan et~al\mbox{.}(2025)]%
        {panStratumSystemHardwareCoDesign2025b}
\bibfield{author}{\bibinfo{person}{Yue Pan}, \bibinfo{person}{Zihan Xia}, \bibinfo{person}{Po-Kai Hsu}, \bibinfo{person}{Lanxiang Hu}, \bibinfo{person}{Hyungyo Kim}, \bibinfo{person}{Janak Sharda}, \bibinfo{person}{Minxuan Zhou}, \bibinfo{person}{Nam~Sung Kim}, \bibinfo{person}{Shimeng Yu}, \bibinfo{person}{Tajana Rosing}, {and} \bibinfo{person}{Mingu Kang}.} \bibinfo{year}{2025}\natexlab{}.
\newblock \showarticletitle{Stratum: {{System-Hardware Co-Design}} with {{Tiered Monolithic 3D-Stackable DRAM}} for {{Efficient MoE Serving}}}. In \bibinfo{booktitle}{\emph{Proceedings of the 58th {{IEEE}}/{{ACM International Symposium}} on {{Microarchitecture}}}} \emph{(\bibinfo{series}{{{MICRO}} '25})}. \bibinfo{publisher}{Association for Computing Machinery}, \bibinfo{address}{New York, NY, USA}, \bibinfo{pages}{1--17}.
\newblock
\showISBNx{979-8-4007-1573-0}
\showeprint[arxiv]{2510.05245}~[cs]
\href{https://doi.org/10.1145/3725843.3756043}{doi:\nolinkurl{10.1145/3725843.3756043}}


\bibitem[Park et~al\mbox{.}(2024)]%
        {parkAttAccUnleashingPower2024}
\bibfield{author}{\bibinfo{person}{Jaehyun Park}, \bibinfo{person}{Jaewan Choi}, \bibinfo{person}{Kwanhee Kyung}, \bibinfo{person}{Michael~Jaemin Kim}, \bibinfo{person}{Yongsuk Kwon}, \bibinfo{person}{Nam~Sung Kim}, {and} \bibinfo{person}{Jung~Ho Ahn}.} \bibinfo{year}{2024}\natexlab{}.
\newblock \showarticletitle{{{AttAcc}}! {{Unleashing}} the {{Power}} of {{PIM}} for {{Batched Transformer-based Generative Model Inference}}}. In \bibinfo{booktitle}{\emph{Proceedings of the 29th {{ACM International Conference}} on {{Architectural Support}} for {{Programming Languages}} and {{Operating Systems}}, {{Volume}} 2}}. \bibinfo{publisher}{ACM}, \bibinfo{address}{La Jolla CA USA}, \bibinfo{pages}{103--119}.
\newblock
\showISBNx{979-8-4007-0385-0}
\href{https://doi.org/10.1145/3620665.3640422}{doi:\nolinkurl{10.1145/3620665.3640422}}


\bibitem[Seo et~al\mbox{.}(2025)]%
        {seoFACILFlexibleDRAM2025}
\bibfield{author}{\bibinfo{person}{Seong~Hoon Seo}, \bibinfo{person}{Junghoon Kim}, \bibinfo{person}{Donghyun Lee}, \bibinfo{person}{Seonah Yoo}, \bibinfo{person}{Seokwon Moon}, \bibinfo{person}{Yeonhong Park}, {and} \bibinfo{person}{Jae~W. Lee}.} \bibinfo{year}{2025}\natexlab{}.
\newblock \showarticletitle{{{FACIL}}: {{Flexible DRAM Address Mapping}} for {{SoC-PIM Cooperative On-device LLM Inference}}}. In \bibinfo{booktitle}{\emph{2025 {{IEEE International Symposium}} on {{High Performance Computer Architecture}} ({{HPCA}})}}. \bibinfo{pages}{1720--1733}.
\newblock
\href{https://doi.org/10.1109/HPCA61900.2025.00127}{doi:\nolinkurl{10.1109/HPCA61900.2025.00127}}


\bibitem[Song et~al\mbox{.}(2026)]%
        {song2026SemBlockSemantic}
\bibfield{author}{\bibinfo{person}{Xinrui Song}, \bibinfo{person}{Zhuoran Wang}, \bibinfo{person}{Mingju Gao}, {and} \bibinfo{person}{Hao Tang}.} \bibinfo{year}{2026}\natexlab{}.
\newblock \bibinfo{title}{{{SemBlock}}: {{Semantic Boundary Dynamic Blocks}} for {{Diffusion LLMs}}}.
\newblock
\href{https://doi.org/10.48550/ARXIV.2606.04964}{doi:\nolinkurl{10.48550/ARXIV.2606.04964}}


\bibitem[Song et~al\mbox{.}(2025)]%
        {song2025SparsedLLMAccelerating}
\bibfield{author}{\bibinfo{person}{Yuerong Song}, \bibinfo{person}{Xiaoran Liu}, \bibinfo{person}{Ruixiao Li}, \bibinfo{person}{Zhigeng Liu}, \bibinfo{person}{Zengfeng Huang}, \bibinfo{person}{Qipeng Guo}, \bibinfo{person}{Ziwei He}, {and} \bibinfo{person}{Xipeng Qiu}.} \bibinfo{year}{2025}\natexlab{}.
\newblock \bibinfo{title}{Sparse-{{dLLM}}: {{Accelerating Diffusion LLMs}} with {{Dynamic Cache Eviction}}}.
\newblock
\showeprint[arxiv]{2508.02558}~[cs.CL]
\href{https://doi.org/10.48550/arXiv.2508.02558}{doi:\nolinkurl{10.48550/arXiv.2508.02558}}


\bibitem[Sun et~al\mbox{.}(2012)]%
        {sun2012DSENTTool}
\bibfield{author}{\bibinfo{person}{Chen Sun}, \bibinfo{person}{Chia-Hsin~Owen Chen}, \bibinfo{person}{George Kurian}, \bibinfo{person}{Lan Wei}, \bibinfo{person}{Jason Miller}, \bibinfo{person}{Anant Agarwal}, \bibinfo{person}{Li-Shiuan Peh}, {and} \bibinfo{person}{Vladimir Stojanovic}.} \bibinfo{year}{2012}\natexlab{}.
\newblock \showarticletitle{{{DSENT}} - {{A Tool Connecting Emerging Photonics}} with {{Electronics}} for {{Opto-Electronic Networks}}-on-{{Chip Modeling}}}. In \bibinfo{booktitle}{\emph{2012 {{IEEE}}/{{ACM Sixth International Symposium}} on {{Networks}}-on-{{Chip}}}}. \bibinfo{publisher}{IEEE}, \bibinfo{address}{Lyngby, Denmark}, \bibinfo{pages}{201--210}.
\newblock
\showISBNx{978-1-4673-0973-8 978-0-7695-4677-3}
\href{https://doi.org/10.1109/NOCS.2012.31}{doi:\nolinkurl{10.1109/NOCS.2012.31}}


\bibitem[Tian et~al\mbox{.}(2024)]%
        {tianNDPBridgeEnablingCrossBank2024a}
\bibfield{author}{\bibinfo{person}{Boyu Tian}, \bibinfo{person}{Yiwei Li}, \bibinfo{person}{Li Jiang}, \bibinfo{person}{Shuangyu Cai}, {and} \bibinfo{person}{Mingyu Gao}.} \bibinfo{year}{2024}\natexlab{}.
\newblock \showarticletitle{{{NDPBridge}}: {{Enabling Cross-Bank Coordination}} in {{Near-DRAM-Bank Processing Architectures}}}. In \bibinfo{booktitle}{\emph{2024 {{ACM}}/{{IEEE}} 51st {{Annual International Symposium}} on {{Computer Architecture}} ({{ISCA}})}}. \bibinfo{publisher}{IEEE}, \bibinfo{address}{Buenos Aires, Argentina}, \bibinfo{pages}{628--643}.
\newblock
\showISBNx{979-8-3503-2658-1}
\href{https://doi.org/10.1109/ISCA59077.2024.00052}{doi:\nolinkurl{10.1109/ISCA59077.2024.00052}}


\bibitem[{UCIe Consortium}(2024)]%
        {ucie2024Spec2}
\bibfield{author}{\bibinfo{person}{{UCIe Consortium}}.} \bibinfo{year}{2024}\natexlab{}.
\newblock \bibinfo{title}{{UCIe} Specification 2.0}.
\newblock
\urldef\tempurl%
\url{https://www.uciexpress.org/2-0-spec-download}
\showURL{%
\tempurl}


\bibitem[Wang et~al\mbox{.}(2026b)]%
        {wang2026WhenCommit}
\bibfield{author}{\bibinfo{person}{Danny Wang}, \bibinfo{person}{Ruihong Qiu}, {and} \bibinfo{person}{Zi Huang}.} \bibinfo{year}{2026}\natexlab{b}.
\newblock \bibinfo{title}{When to {{Commit}}? {{Towards Variable-Size Self-Contained Blocks}} for {{Discrete Diffusion Language Models}}}.
\newblock
\href{https://doi.org/10.48550/ARXIV.2604.23994}{doi:\nolinkurl{10.48550/ARXIV.2604.23994}}


\bibitem[Wang et~al\mbox{.}(2026a)]%
        {wang2026CreditDecodingAccelerating}
\bibfield{author}{\bibinfo{person}{Kangyu Wang}, \bibinfo{person}{Zhiyun Jiang}, \bibinfo{person}{Haibo Feng}, \bibinfo{person}{Weijia Zhao}, \bibinfo{person}{Lin Liu}, \bibinfo{person}{Jianguo Li}, \bibinfo{person}{Zhenzhong Lan}, {and} \bibinfo{person}{Weiyao Lin}.} \bibinfo{year}{2026}\natexlab{a}.
\newblock \showarticletitle{{{CreditDecoding}}: {{Accelerating Parallel Decoding}} in {{Diffusion Large Language Models}} with {{Trace Credit}}}. In \bibinfo{booktitle}{\emph{Proceedings of the 64th {{Annual Meeting}} of the {{Association}} for {{Computational Linguistics}} ({{Volume}} 1: {{Long Papers}})}}, \bibfield{editor}{\bibinfo{person}{Maria Liakata}, \bibinfo{person}{Viviane~P. Moreira}, \bibinfo{person}{Jiajun Zhang}, {and} \bibinfo{person}{David Jurgens}} (Eds.). \bibinfo{publisher}{Association for Computational Linguistics}, \bibinfo{address}{San Diego, California, United States}, \bibinfo{pages}{11105--11123}.
\newblock
\showISBNx{979-8-89176-390-6}
\href{https://doi.org/10.18653/v1/2026.acl-long.509}{doi:\nolinkurl{10.18653/v1/2026.acl-long.509}}


\bibitem[Wang et~al\mbox{.}(2023)]%
        {wang135GBpsGbit2023}
\bibfield{author}{\bibinfo{person}{Song Wang}, \bibinfo{person}{Bing Yu}, \bibinfo{person}{Wenwu Xiao}, \bibinfo{person}{Fujun Bai}, \bibinfo{person}{Xiaodong Long}, \bibinfo{person}{Liang Bai}, \bibinfo{person}{Xuerong Jia}, \bibinfo{person}{Fengguo Zuo}, \bibinfo{person}{Jie Tan}, \bibinfo{person}{Yixin Guo}, \bibinfo{person}{Peng Sun}, \bibinfo{person}{Jun Zhou}, \bibinfo{person}{Qiong Zhan}, \bibinfo{person}{Sheng Hu}, \bibinfo{person}{Yu Zhou}, \bibinfo{person}{Yi Kang}, \bibinfo{person}{Qiwei Ren}, {and} \bibinfo{person}{Xiping Jiang}.} \bibinfo{year}{2023}\natexlab{}.
\newblock \showarticletitle{A 135 {{GBps}}/{{Gbit}} 0.66 {{pJ}}/bit {{Stacked Embedded DRAM}} with {{Multilayer Arrays}} by {{Fine Pitch Hybrid Bonding}} and {{Mini-TSV}}}. In \bibinfo{booktitle}{\emph{2023 {{IEEE Symposium}} on {{VLSI Technology}} and {{Circuits}} ({{VLSI Technology}} and {{Circuits}})}}. \bibinfo{pages}{1--2}.
\newblock
\href{https://doi.org/10.23919/VLSITechnologyandCir57934.2023.10185427}{doi:\nolinkurl{10.23919/VLSITechnologyandCir57934.2023.10185427}}


\bibitem[Wu et~al\mbox{.}(2026a)]%
        {wu2026FastdLLMV2}
\bibfield{author}{\bibinfo{person}{Chengyue Wu}, \bibinfo{person}{Hao Zhang}, \bibinfo{person}{Shuchen Xue}, \bibinfo{person}{Shizhe Diao}, \bibinfo{person}{Yonggan Fu}, \bibinfo{person}{Zhijian Liu}, \bibinfo{person}{Pavlo Molchanov}, \bibinfo{person}{Ping Luo}, \bibinfo{person}{Song Han}, {and} \bibinfo{person}{Enze Xie}.} \bibinfo{year}{2026}\natexlab{a}.
\newblock \showarticletitle{Fast-{{dLLM}} v2: {{Efficient Block-Diffusion LLM}}}. In \bibinfo{booktitle}{\emph{The {{Fourteenth International Conference}} on {{Learning Representations}}}}.
\newblock
\urldef\tempurl%
\url{https://openreview.net/forum?id=1NZ3DHF9nT}
\showURL{%
\tempurl}


\bibitem[Wu et~al\mbox{.}(2026b)]%
        {wu2026FastdLLMTrainingfree}
\bibfield{author}{\bibinfo{person}{Chengyue Wu}, \bibinfo{person}{Hao Zhang}, \bibinfo{person}{Shuchen Xue}, \bibinfo{person}{Zhijian Liu}, \bibinfo{person}{Shizhe Diao}, \bibinfo{person}{Ligeng Zhu}, \bibinfo{person}{Ping Luo}, \bibinfo{person}{Song Han}, {and} \bibinfo{person}{Enze Xie}.} \bibinfo{year}{2026}\natexlab{b}.
\newblock \showarticletitle{Fast-{{dLLM}}: {{Training-free Acceleration}} of {{Diffusion LLM}} by {{Enabling KV Cache}} and {{Parallel Decoding}}}. In \bibinfo{booktitle}{\emph{The {{Fourteenth International Conference}} on {{Learning Representations}}}}.
\newblock
\urldef\tempurl%
\url{https://openreview.net/forum?id=3Z3Is6hnOT}
\showURL{%
\tempurl}


\bibitem[Xie et~al\mbox{.}(2021)]%
        {xie2021SpaceASparse}
\bibfield{author}{\bibinfo{person}{Xinfeng Xie}, \bibinfo{person}{Zheng Liang}, \bibinfo{person}{Peng Gu}, \bibinfo{person}{Abanti Basak}, \bibinfo{person}{Lei Deng}, \bibinfo{person}{Ling Liang}, \bibinfo{person}{Xing Hu}, {and} \bibinfo{person}{Yuan Xie}.} \bibinfo{year}{2021}\natexlab{}.
\newblock \showarticletitle{{{SpaceA}}: {{Sparse Matrix Vector Multiplication}} on {{Processing-in-Memory Accelerator}}}. In \bibinfo{booktitle}{\emph{2021 {{IEEE International Symposium}} on {{High-Performance Computer Architecture}} ({{HPCA}})}}. \bibinfo{pages}{570--583}.
\newblock
\href{https://doi.org/10.1109/HPCA51647.2021.00055}{doi:\nolinkurl{10.1109/HPCA51647.2021.00055}}


\bibitem[Ye et~al\mbox{.}(2025)]%
        {ye2025Dream7BDiffusion}
\bibfield{author}{\bibinfo{person}{Jiacheng Ye}, \bibinfo{person}{Zhihui Xie}, \bibinfo{person}{Lin Zheng}, \bibinfo{person}{Jiahui Gao}, \bibinfo{person}{Zirui Wu}, \bibinfo{person}{Xin Jiang}, \bibinfo{person}{Zhenguo Li}, {and} \bibinfo{person}{Lingpeng Kong}.} \bibinfo{year}{2025}\natexlab{}.
\newblock \bibinfo{title}{Dream {{7B}}: {{Diffusion Large Language Models}}}.
\newblock
\showeprint[arxiv]{2508.15487}~[cs]
\href{https://doi.org/10.48550/arXiv.2508.15487}{doi:\nolinkurl{10.48550/arXiv.2508.15487}}


\bibitem[Yuan et~al\mbox{.}(2024)]%
        {yuan2024LLMInference}
\bibfield{author}{\bibinfo{person}{Zhihang Yuan}, \bibinfo{person}{Yuzhang Shang}, \bibinfo{person}{Yang Zhou}, \bibinfo{person}{Zhen Dong}, \bibinfo{person}{Zhe Zhou}, \bibinfo{person}{Chenhao Xue}, \bibinfo{person}{Bingzhe Wu}, \bibinfo{person}{Zhikai Li}, \bibinfo{person}{Qingyi Gu}, \bibinfo{person}{Yong~Jae Lee}, \bibinfo{person}{Yan Yan}, \bibinfo{person}{Beidi Chen}, \bibinfo{person}{Guangyu Sun}, {and} \bibinfo{person}{Kurt Keutzer}.} \bibinfo{year}{2024}\natexlab{}.
\newblock \bibinfo{title}{{{LLM Inference Unveiled}}: {{Survey}} and {{Roofline Model Insights}}}.
\newblock
\showeprint[arxiv]{2402.16363}~[cs.CL]
\href{https://doi.org/10.48550/arXiv.2402.16363}{doi:\nolinkurl{10.48550/arXiv.2402.16363}}


\bibitem[Yue et~al\mbox{.}(2024)]%
        {yueExploitingSimilarityOpportunities2024}
\bibfield{author}{\bibinfo{person}{Zhiheng Yue}, \bibinfo{person}{Huizheng Wang}, \bibinfo{person}{Jiahao Fang}, \bibinfo{person}{Jinyi Deng}, \bibinfo{person}{Guangyang Lu}, \bibinfo{person}{Fengbin Tu}, \bibinfo{person}{Ruiqi Guo}, \bibinfo{person}{Yuxuan Li}, \bibinfo{person}{Yubin Qin}, \bibinfo{person}{Yang Wang}, \bibinfo{person}{Chao Li}, \bibinfo{person}{Huiming Han}, \bibinfo{person}{Shaojun Wei}, \bibinfo{person}{Yang Hu}, {and} \bibinfo{person}{Shouyi Yin}.} \bibinfo{year}{2024}\natexlab{}.
\newblock \showarticletitle{Exploiting {{Similarity Opportunities}} of {{Emerging Vision AI Models}} on {{Hybrid Bonding Architecture}}}. In \bibinfo{booktitle}{\emph{2024 {{ACM}}/{{IEEE}} 51st {{Annual International Symposium}} on {{Computer Architecture}} ({{ISCA}})}}. \bibinfo{publisher}{IEEE}, \bibinfo{address}{Buenos Aires, Argentina}, \bibinfo{pages}{396--409}.
\newblock
\showISBNx{979-8-3503-2658-1}
\href{https://doi.org/10.1109/ISCA59077.2024.00037}{doi:\nolinkurl{10.1109/ISCA59077.2024.00037}}


\bibitem[Yun et~al\mbox{.}(2024)]%
        {yunDuplexDeviceLarge2024a}
\bibfield{author}{\bibinfo{person}{Sungmin Yun}, \bibinfo{person}{Kwanhee Kyung}, \bibinfo{person}{Juhwan Cho}, \bibinfo{person}{Jaewan Choi}, \bibinfo{person}{Jongmin Kim}, \bibinfo{person}{Byeongho Kim}, \bibinfo{person}{Sukhan Lee}, \bibinfo{person}{Kyomin Sohn}, {and} \bibinfo{person}{Jung~Ho Ahn}.} \bibinfo{year}{2024}\natexlab{}.
\newblock \showarticletitle{Duplex: A Device for Large Language Models with Mixture of Experts, Grouped Query Attention, and Continuous Batching}. In \bibinfo{booktitle}{\emph{Proceedings of the 2024 57th IEEE/ACM International Symposium on Microarchitecture}} \emph{(\bibinfo{series}{MICRO '24})}. \bibinfo{publisher}{IEEE Press}, \bibinfo{address}{Austin, TX, USA}, \bibinfo{pages}{1429--1443}.
\newblock
\href{https://doi.org/10.1109/MICRO61859.2024.00105}{doi:\nolinkurl{10.1109/MICRO61859.2024.00105}}


\bibitem[Zhao et~al\mbox{.}(2026)]%
        {zhao2026RethinkingUnified}
\bibfield{author}{\bibinfo{person}{Shixin Zhao}, \bibinfo{person}{Lian Liu}, \bibinfo{person}{Tianhua Han}, \bibinfo{person}{Mengdi Wang}, \bibinfo{person}{Yinhe Han}, {and} \bibinfo{person}{Ying Wang}.} \bibinfo{year}{2026}\natexlab{}.
\newblock \bibinfo{title}{Rethinking {{Unified Memory}} for {{NPU-PIM Systems}}: {{Dual-View Memory}} for {{Dynamic Inference}} of {{LLM}}}.
\newblock
\href{https://doi.org/10.48550/ARXIV.2608.06989}{doi:\nolinkurl{10.48550/ARXIV.2608.06989}}


\bibitem[Zhou et~al\mbox{.}(2023)]%
        {zhouDIMMLinkEnablingEfficient2023}
\bibfield{author}{\bibinfo{person}{Zhe Zhou}, \bibinfo{person}{Cong Li}, \bibinfo{person}{Fan Yang}, {and} \bibinfo{person}{Guangyu Sun}.} \bibinfo{year}{2023}\natexlab{}.
\newblock \showarticletitle{{{DIMM-Link}}: {{Enabling Efficient Inter-DIMM Communication}} for {{Near-Memory Processing}}}. In \bibinfo{booktitle}{\emph{2023 {{IEEE International Symposium}} on {{High-Performance Computer Architecture}} ({{HPCA}})}}. \bibinfo{pages}{302--316}.
\newblock
\href{https://doi.org/10.1109/HPCA56546.2023.10071005}{doi:\nolinkurl{10.1109/HPCA56546.2023.10071005}}


\bibitem[Zhu et~al\mbox{.}(2026)]%
        {zhu2026DynamicChunking}
\bibfield{author}{\bibinfo{person}{Yichen Zhu}, \bibinfo{person}{Xiaoming Shi}, \bibinfo{person}{Peng Zhao}, \bibinfo{person}{Weiyu Chen}, \bibinfo{person}{Debing Zhang}, {and} \bibinfo{person}{James Kwok}.} \bibinfo{year}{2026}\natexlab{}.
\newblock \bibinfo{title}{Dynamic {{Chunking}} for {{Diffusion Language Models}}}.
\newblock
\href{https://doi.org/10.48550/ARXIV.2605.15676}{doi:\nolinkurl{10.48550/ARXIV.2605.15676}}


\end{thebibliography}
\end{document}